\documentclass[prb,twocolumn]{revtex4-1}
\setcitestyle{numbers,square}
\usepackage[table, dvipsnames]{xcolor}
\usepackage{graphicx}
\usepackage{amssymb}
\usepackage{dcolumn}
\usepackage{float}
\usepackage{bm}
\usepackage{multirow}
\usepackage{booktabs}
\usepackage[T1]{fontenc}
\usepackage[utf8]{inputenc}
\usepackage{lmodern}
\usepackage{color}
\usepackage{makecell}
\usepackage{tikz}
\usepackage{pgfplots}
\usepackage{mathtools}
\usepackage{physics}
\usepackage{amsmath}
\usepackage{setspace}
\usepackage{ragged2e}

\usepackage{tikz}
\usetikzlibrary{patterns,decorations.markings}

\usepackage[colorlinks=true,linkcolor=red]{hyperref}

\newcommand{\mathleft}{\@fleqntrue\@mathmargin0pt}

\newcolumntype{M}[1]{>{\centering\arraybackslash}m{#1}}

\DeclareMathAlphabet{\bi}{OML}{cmm}{b}{it}
\newcommand{\Gloop}[2]{%
	
	\draw[
	postaction={
		decorate,
		decoration={
			markings,
			mark=at position 0.55 with {\arrow{>}}
		}
	}
	]
	(0,0)
	.. controls (0.55,0.55) and (1.45,0.55) ..
	(2,0);
	
	\draw[
	postaction={
		decorate,
		decoration={
			markings,
			mark=at position 0.55 with {\arrow{>}}
		}
	}
	]
	(2,0)
	.. controls (1.45,-0.55) and (0.55,-0.55) ..
	(0,0);
	
	\draw[fill=white] (0,0) circle (0.055);
	\draw[fill=white] (2,0) circle (0.055);
	
	\node at (1,0.76)
	{\fontsize{14}{16}\selectfont $#1$};
	
	\node at (1,-0.76)
	{\fontsize{14}{16}\selectfont $#2$};
}
\newcommand{\dressedloop}[2]{%
	
	\draw[
	postaction={
		decorate,
		decoration={
			markings,
			mark=at position 0.55 with {\arrow{>}}
		}
	}
	]
	(0,0)
	.. controls (0.55,0.55) and (1.25,0.55) ..
	(1.80,0.42);
	
	\draw[
	postaction={
		decorate,
		decoration={
			markings,
			mark=at position 0.55 with {\arrow{>}}
		}
	}
	]
	(1.80,-0.42)
	.. controls (1.25,-0.55) and (0.55,-0.55) ..
	(0,0);
	
	\draw
	(1.80,-0.42) -- (1.80,0.42);
	
	\fill[pattern=crosshatch]
	(1.80,-0.42) --
	(1.80,0.42) --
	(2.58,0) --
	cycle;
	
	\draw
	(1.80,-0.42) --
	(1.80,0.42) --
	(2.58,0) --
	cycle;
	
	\fill (1.80,-0.42) circle (0.065);
	\fill (1.80,0.42) circle (0.065);
	
	\draw[fill=white]
	(0,0) circle (0.055);
	
	\draw[fill=white]
	(2.58,0) circle (0.055);
	
	\node at (1,0.80)
	{\fontsize{14}{16}\selectfont $#1$};
	
	\node at (1,-0.85)
	{\fontsize{14}{16}\selectfont $#2$};
}

\def\be{\begin{equation}}
\def\ee{\end{equation}}
\def\bearr{\begin{eqnarray}}
\def\eearr{\end{eqnarray}}

\begin{document}
	
	\title{
		Operator Framework for the Magneto-Optical Hall Response of Disordered Systems
	}
	\bigskip
	\author{Sushmita Saha and Alestin Mawrie}
	\normalsize
	\affiliation{Department of Physics, Indian Institute of Technology Indore, Simrol, Indore-453552, India}
	\date{\today}

	\begin{abstract}
		Disorder-induced vertex corrections in Landau-quantized systems become challenging when current operators possess a nontrivial Landau-level ladder-operator structure. Here, we develop a general operator framework for disorder-averaged magneto-optical response in systems with higher-order momentum Hamiltonians, retaining the full pseudospin-Landau-orbital structure for arbitrary topological charge $m\geq1$. We apply this framework to tilted, disordered multi-Weyl semimetals and uncover orbital-resolved optical selectivity within the conventional $\Delta n=\pm1$ selection rule. While the two allowed
		transition directions probe distinct orbital components in the untilted limit, finite tilt activates complementary orbital channels without changing the dominant contributions. We further uncover channel-selective disorder renormalization: bulk-involving transitions acquire substantial vertex corrections, whereas the chiral-chiral channel remains unaffected by vertex dressing despite disorder-induced spectral broadening.
	\end{abstract}
	
	\email{amawrie@iiti.ac.in}
	
	\maketitle

	\textit{Introduction}: 
Disorder significantly influences the transport and optical responses of topological quantum materials~\cite{Fradkin1986,Roy2016,Pixley2016,Sbierski2014,Syzranov2015,Syzranov2018}. Within linear-response theory, impurity scattering is incorporated through self-energy and vertex corrections, accounting for disorder-induced modifications to single-particle propagators and response vertices, respectively~\cite{Mahan2000}. Their consistent treatment is essential for obtaining conserving response functions~\cite{Baym1,Baym2,Flensberg}, and has been extensively developed for Dirac and Weyl systems~\cite{Fradkin1986,Pixley2016,Pixley2015,Klier2015,Klier_SCBA,Klier2017,Behrends2018}. Optical conductivity, in particular, provides a means of probing disorder-induced modifications to the electromagnetic response~\cite{Ashby2013,Tabert2016,Hosur2012}.

A magnetic field generates Landau levels with nontrivial internal structures and characteristic magneto-optical responses~\cite{Ashby2013,Nielsen1983,Stalhammar2020,Yuan2018,Jiang2018,Zhao2022,Polatkan2020,Polatkan2023}. Although the magneto-optical Hall response has been extensively studied in Dirac~\cite{graphene Hall} and Weyl systems~\cite{Ashby2013,Stalhammar2020,Weyl Hall,Generic,Liu2023}, how disorder renormalizes individual Landau-level transitions remains largely unexplored. Understanding impurity-scattering effects on transitions between different Landau-level branches is therefore essential for a microscopic description of disorder-induced magneto-optical phenomena~\cite{Khalaf2017}.

A central challenge arises from the internal structure of Landau-level
eigenstates in multi-Weyl semimetals, described by higher-order
momentum Hamiltonians $H(\mathbf{k})\sim k_\pm^m$
~\cite{Fang2012,Abergel2007,Ahn2017}. %Similar nontrivial spinor-orbital structures also arise in systems with Rashba spin-orbit coupling, including two-dimensional electron and hole gases ~\cite{Wang2003,Hakioglu2011}.
These systems host dispersive bulk and chiral Landau levels with distinct pseudospin and orbital compositions, giving rise to different optical transition channels \cite{Generic,Sun2017,Das2026}. Their current vertices also contain Landau-level ladder operators acting nontrivially in the Landau-orbital Hilbert space. For conventional Weyl semimetals ($m=1$)~\cite{Stalhammar2020}, these operators reduce to the identity, recovering the familiar Pauli-matrix structure, whereas for $m>1$ they retain their nontrivial ladder-operator character~\cite{Abergel2007}. Consequently, constructing self-energy and Bethe-Salpeter kernels~\cite{PseudoSpin2021} requires an explicit treatment of both pseudospin and Landau-orbital degrees of freedom.
	
	In this paper, we develop a general operator framework for disorder-dressed Green's functions and response kernels in the combined pseudospin-Landau-orbital basis for arbitrary $m\geq1$, recovering the conventional linear limit. We apply this framework to disordered multi-Weyl semimetals (mWSMs) with an in-plane quadratic tilt. The resulting current operators exhibit additional orbital selectivity within the conventional $\Delta n=\pm1$ optical selection rule~\cite{Ashby2013,Stalhammar2020,Zhao2022}, which specifies the allowed change in Landau-level index but not the orbital components contributing to individual transitions. We show that the two allowed transition directions probe distinct Landau-orbital components without tilt, while the tilt activates complementary orbital channels without modifying the selection rule. This orbital resolution connects individual optical resonances to their microscopic transitions. We further identify finite vertex corrections for bulk-involving transitions, whereas the leading-order vertex correction vanishes for chiral-chiral transitions, even in
	the presence of disorder-induced spectral broadening.

	\textit{Landau Quantization and Green's Function
		in the Pseudospin-Landau-Orbital Basis}:
	We consider the low-energy continuum Hamiltonian of a
	multi-Weyl semimetal with Weyl nodes located at
	$\mathbf{k}=(0,0,\eta Q/2)$,
	\begin{equation}
	H_0=
	\mathcal{A}\left(k_-^m\sigma_+
	+k_+^m\sigma_-\right)
	+\hbar\eta v_z
	\left(k_z+\eta\frac{Q}{2}\right)\sigma_z
	\label{eq:Hamiltonian}
	\end{equation}
	Here, $k_\pm=k_x\pm ik_y$, $\eta=\pm1$ labels the
	Weyl-node chirality, and $m$ denotes its topological
	charge. The parameter $\mathcal{A}$ characterizes the
	$m$th-order transverse momentum coupling, $v_z$ denotes the velocity parameter along the $z$-direction, governing the linear dispersion along the momentum $k_z$, and $Q$
	denotes the momentum-space separation between the
	two Weyl nodes.
	A uniform magnetic field $\mathbf{B}=B\hat{z}$ is
	introduced through the minimal substitution
	$\hbar\mathbf{k}\rightarrow\boldsymbol{\Pi}
	=\mathbf{p}+e\mathbf{A}$, with the vector potential
	$\mathbf{A}=(-yB,0,0)$. Defining the Landau-level
	ladder operators
	$a=\ell_B(\Pi_x-i\Pi_y)/(\sqrt{2}\hbar)$ and
	$a^\dagger=\ell_B(\Pi_x+i\Pi_y)/(\sqrt{2}\hbar)$, where
	$\ell_B=\sqrt{\hbar/eB}$ is the magnetic length,
	the Hamiltonian takes the form
	\begin{equation}
	H_0=
	\tilde{\mathcal{A}}_m
	\begin{pmatrix}
	0&a^m\\
	(a^\dagger)^m&0
	\end{pmatrix}
	+\hbar\eta v_z
	\left(k_z+\eta\frac{Q}{2}\right)\sigma_z,
	\label{eq:HLL}
	\end{equation}
	where
	$\tilde{\mathcal{A}}_m
	=\mathcal{A}(\sqrt{2}/\ell_B)^m$.
	The resulting Landau-level spectrum \cite{Generic} separates into
	bulk states ($n\geq m$), characterized by two
	branches $s=\pm1$, and chiral states ($n<m$).
	Their energy eigenvalues are given by
	\begin{equation}
	\left.
	\begin{aligned}
	E_{\eta,n,s}^{\mathcal{B}}(k_z)
	&=s
	\sqrt{
		\left[
		\hbar v_z\left(k_z+\eta\frac{Q}{2}\right)
		\right]^2
		+
		\frac{\tilde{\mathcal{A}}_m^2n!}{(n-m)!}
	},\\
	E_{\eta,n}^{\rm ch}(k_z)
	&=
	-\hbar\eta v_z
	\left(k_z+\eta\frac{Q}{2}\right).
	\end{aligned}
	\right\}
	\label{eq:LL_energies}
	\end{equation}
	The bulk spectrum has two dispersive branches, whereas the $m$ degenerate chiral levels disperse linearly along $k_z$. In the combined pseudospin-Landau-orbital basis, their eigenstates are
	\begin{equation}
	\left.
	\begin{aligned}
	|n,s\rangle
	&=p_n^s(k_z)|\uparrow,n-m\rangle\\
	&\quad+r_n^s(k_z)|\downarrow,n\rangle,
	\quad \text{ for }n\geq m,\\
	|n_{\rm ch}\rangle
	&=|\downarrow,n\rangle,
	\quad \text{ for }n<m.
	\end{aligned}
	\right\}
	\label{eq:LL_eigenstates}
	\end{equation}
	The coefficients of the bulk eigenstates are
	\begin{equation}
	\left.
	\begin{aligned}p_n^s(k_z)=\!\dfrac{-s}{\sqrt{2}}
	\sqrt{1+\dfrac{E_{\eta,n}^{\rm ch}(k_z)}{E^\mathcal B_{\eta,n,s}(k_z)}}\\
	r_n^s(k_z)=\!\dfrac{1}{\sqrt{2}}
	\sqrt{1-\dfrac{E_{\eta,n}^{\rm ch}(k_z)}{E^\mathcal B_{\eta,n,s}(k_z)}}
	\end{aligned}
	\right\}.
	\label{eq:LL_coefficients}
	\end{equation}
	and the two orthogonal pseudospin-Landau-orbital basis
	states appearing in Eq.~\eqref{eq:LL_eigenstates}
	are explicitly defined as
	\begin{equation}
	\begin{aligned}
	|\uparrow,n-m\rangle
	&\equiv
	|\uparrow\rangle\otimes|\phi_{n-m}\rangle
	=
	\begin{pmatrix}
	1\\0
	\end{pmatrix}
	\otimes|\phi_{n-m}\rangle,\\
	|\downarrow,n\rangle
	&\equiv
	|\downarrow\rangle\otimes|\phi_n\rangle
	=
	\begin{pmatrix}
	0\\1
	\end{pmatrix}
	\otimes|\phi_n\rangle,
	\end{aligned}
	\label{eq:pseudospin_LL_basis}
	\end{equation}
	where $|\phi_n\rangle$ is the $n$th harmonic-oscillator state centered at $y_0=\ell_B^2 k_x$ in the chosen Landau gauge. Retaining this tensor-product structure makes the coupled pseudospin and orbital degrees of freedom explicit: bulk eigenstates contain both components, whereas chiral states occupy only $|\downarrow,n\rangle$. Within this pseudospin-Landau-orbital
	representation, we derive the disorder-dressed
	retarded and advanced Green's functions as
	\begin{equation}
	G_\eta^\beta(\varepsilon,k_z)
	=
	2i\sum_{n=0}^{\infty}
	\frac{
		\mathcal{D}_n^\beta(\varepsilon,k_z)
	}{
		\varepsilon_\beta^{\,2}
		-{\Delta}_{\eta,n}^2(k_z)
	},
	\label{greens_main}
	\end{equation}
	where $\varepsilon_\beta=\varepsilon+i\hbar\beta/2\tau_q$ with
	$\beta=+/-$ denoting the retarded/advanced component,
	and $\tau_q$ is the quantum lifetime associated with impurity scattering~\cite{Klier_SCBA, MiranskyShovkovy2015}.
	Also, 
		\begin{equation}
\Delta_{\eta,n}(k_z)=
		\begin{cases}
		\vert E_{\eta,n}^{\rm ch}(k_z)\vert, & n<m,\\[1mm]
		\vert\,E_{\eta,n,s}^{\mathcal{B}}(k_z)\vert, & n\geq m,
		\end{cases}\label{Delta_nkz}
		\end{equation}
	The numerator $\mathcal D_n^\beta(\varepsilon,k_z)$ encodes the pseudospin-Landau-orbital structure as,
	\vspace{0.5cm}
	\begin{widetext}
	\begin{equation}
\left.
\begin{aligned}
\mathcal{D}_{n\ge m}^{\beta}{}&(\varepsilon,k_z)
=
\Big[
\varepsilon_\beta
-\hbar v_z\!\left(k_z+\eta\frac{Q}{2}\right)
\Big]
|\downarrow,n\rangle\langle\downarrow,n| +\tilde{\mathcal A}_m(-2)^m
\Big[
|\downarrow,n\rangle\langle\uparrow,n-m|
+
|\uparrow,n-m\rangle\langle\downarrow,n|
\\
&+(-1)^m
\Big[
\varepsilon_\beta
+\hbar v_z\!\left(k_z+\eta\frac{Q}{2}\right)
\Big]
|\uparrow,n-m\rangle\langle\uparrow,n-m|
\Big], \text{ and }
\\
\mathcal{D}_{n<m}^{\beta}{}&(\varepsilon,k_z)
=
\Big[
\varepsilon_\beta
-\eta \hbar v_z\!\left(k_z+\eta\frac{Q}{2}\right)
\Big]
|\downarrow,n\rangle\langle\downarrow,n|.
\end{aligned}
\right\}
\end{equation}
	\end{widetext}
	This unified bulk and chiral representation provides the starting point for self-energy and current-vertex corrections. Its derivation is given in Appendix~[\ref{Appen_A}] while Appendices~[\ref{AppenA_Sub1} \& \ref{AppenA_Sub2}] establish the mapping to the conventional Hermite-Laguerre representation for arbitrary $m$ and recovers the known single-Weyl result~\cite{Greens_SingleWeyl} for $m=1$.

	% =========================================================
	% FIGURE
	% =========================================================
	\begin{figure}[t]
		\centering
		
		\resizebox{\columnwidth}{!}{%
			\begin{tikzpicture}[
			line width=0.65pt,
			every node/.style={font=\scriptsize}
			]
			
			% =========================================================
			% (a)
			% =========================================================
			% Panel label (a)
			%\node at (0,2.2)
			%{\fontsize{16}{18}\selectfont (a)};
			\node at (0,2.5)
			{\Large(a)};

			% Equation
			\node at (1.85,1.75)
			{\fontsize{14}{14}\selectfont
				$\Sigma_k^{1BA}(\omega)=$};
			
			% Continuous electron line with arrows ON the line
			\draw[
			postaction={
				decorate,
				decoration={
					markings,
					mark=at position 0.11 with {\arrow{<}},
					mark=at position 0.45 with {\arrow{<}},
					mark=at position 0.85 with {\arrow{<}}
				}
			}
			]
			(3.0,1.75) -- (7.0,1.75);
			
			% Impurity points
			\fill (4.05,1.75) circle (0.065);
			\fill (5.55,1.75) circle (0.065);
			
			% Dashed impurity lines
			\draw[dashed] (4.05,1.75) -- (4.85,2.65);
			\draw[dashed] (5.55,1.75) -- (4.85,2.65);
			
			% Star
			\node at (4.85,2.70)
			{\fontsize{14}{14}\selectfont $\boldsymbol{*}$};
			
			% Momenta
			\node at (3.45,1.45)
			{\fontsize{12}{14}\selectfont $\vec k$};
			
			\node at (4.75,1.45)
			{\fontsize{12}{14}\selectfont $\vec q$};
			
			\node at (3.7,2.35)
			{\fontsize{12}{14}\selectfont $\vec k-\vec q$};

			\node at (6.35,1.45)
			{\fontsize{12}{14}\selectfont $\vec k$};
			
			\node at (5.9,2.35)
			{\fontsize{12}{14}\selectfont $\vec q-\vec k$};

			% =========================================================
			% (b)
			% =========================================================
			
			% Equation
			\node at (9.2,1.75)
			{\fontsize{14}{16}\selectfont
				$K_n^{(0)}(\varepsilon,\varepsilon')=$};
			
			% Panel label
			\node at (7.8,2.5)
			{\fontsize{14}{16}\selectfont(b)};
			
			\begin{scope}[shift={(10.75,1.75)}]
			
			% Upper line with arrow directly on line
			\draw[
			postaction={
				decorate,
				decoration={
					markings,
					mark=at position 0.55 with {\arrow{>}}
				}
			}
			]
			(0,0)
			.. controls (0.55,0.55) and (1.45,0.55) ..
			(2,0);
			
			% Lower line with arrow directly on line
			\draw[
			postaction={
				decorate,
				decoration={
					markings,
					mark=at position 0.55 with {\arrow{>}}
				}
			}
			]
			(2,0)
			.. controls (1.45,-0.55) and (0.55,-0.55) ..
			(0,0);
			
			% Open points
			\draw[fill=white] (0,0) circle (0.055);
			\draw[fill=white] (2,0) circle (0.055);
			
			% Green functions
			\node at (1,0.8)
			{\fontsize{14}{16}\selectfont $G_\eta^{\beta}(\varepsilon,k_z)$};
			
			\node at (1,-0.8)
			{\fontsize{14}{16}\selectfont $G_\eta^{\gamma}(\varepsilon',k_z)$};

			\end{scope}
			
			% =========================================================
			% (c)
			% =========================================================
			
			\node at (-0.8,-0.40)
			{\Large (c)};

			% First loop
			\begin{scope}[shift={(0.25,-1.05)}]
			\Gloop
			{\fontsize{14}{16}\selectfont G_\eta^{\rm{1}}(\varepsilon,k_z)}
			{\fontsize{14}{16}\selectfont G_\eta^{1}(\varepsilon',k_z)}
			\end{scope}
			
			\node at (2.55,-1.05) {$-$};
			
			% Second loop
			\begin{scope}[shift={(2.9,-1.05)}]
			\Gloop{G_\eta^{1}(\varepsilon,k_z)}{G_\eta^{-1}(\varepsilon',k_z)}
			\end{scope}
			
			\node at (5.20,-1.05) {$-$};
			
			% Third loop
			\begin{scope}[shift={(5.55,-1.05)}]
			\Gloop{G_\eta^{-1}(\varepsilon),k_z}{G_\eta^{1}(\varepsilon'),k_z}
			\end{scope}
			
			\node at (7.85,-1.05) {$+$};
			
			% Fourth loop
			\begin{scope}[shift={(8.20,-1.05)}]
			\Gloop{G_\eta^{-1}(\varepsilon),k_z}{G_\eta^{-1}(\varepsilon'),k_z}
			\end{scope}
			\end{tikzpicture}%
		}\caption{Diagrammatic representation of self-energy corrections.
			(a) First-Born self-energy $\Sigma_{\mathbf{k}}^{1\mathrm{BA}}(\omega)$.
			(b) Bare kernel $K_n^{(0)}(\varepsilon,\varepsilon')$
			with $G_\eta^{\beta}(\varepsilon,k_z)$ and
			$G_\eta^{\gamma}(\varepsilon',k_z)$.
			(c) Four Green's-function combinations for
			$\beta,\gamma=\pm1$ with their relative signs.}
		\label{self_energy}
		
	\end{figure}
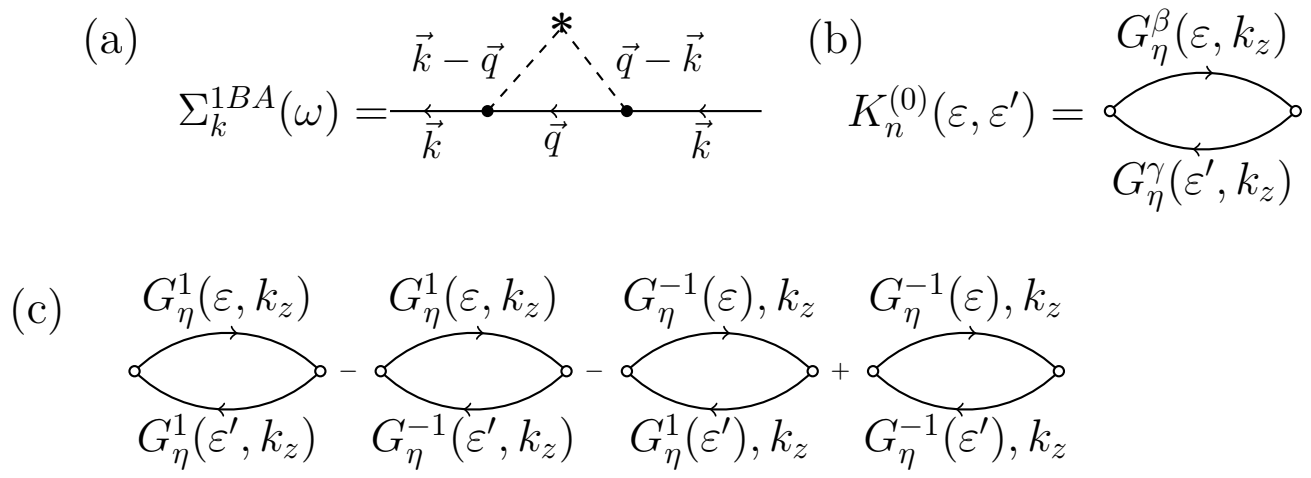
	\noindent\textit{Operator Framework for Disorder-Averaged Magneto-Optical Response}:
	Within Kubo linear-response theory, the optical Hall conductivity follows from the disorder-averaged current-current correlation function. For dilute scalar disorder, $n_{\mathrm{imp}}/n_{\mathrm{el}}\ll1$, where $n_{\mathrm{imp}}$ and $n_{\mathrm{el}}$ are impurity and electron densities, we employ the self-energy insertion \cite{graphene Hall} within the first Born approximation
(Fig.~[\ref{self_energy}(a)]). The bubble diagram (Fig.~[\ref{self_energy}(b)]) yields~\cite{graphene Hall}
	\begin{equation}
	\begin{aligned}
	\sigma_{xy}(\omega)
	=&
	\frac{e^{2}}{h}
	\,\mathrm{Im}
	\,
	\frac{4\pi \hbar}{\omega}
	\int d\varepsilon\, \int d\varepsilon'
	\,
	\frac{f(\varepsilon')-f(\varepsilon)}
	{\varepsilon-\varepsilon'-\hbar\omega-i0^{+}}
	\\
	&\times
	\sum_{n=0}^{\infty}
	K_{n}^{(0)}(\varepsilon,\varepsilon').
	\label{Optical_conductivity}
	\end{aligned}
	\end{equation}
	Here, $\omega$ denotes the angular frequency of the
	incident electromagnetic radiation in the terahertz
	(THz) regime, $f(\varepsilon)$ is the Fermi-Dirac
	distribution function, and the kernel
	$K_n^{(0)}(\varepsilon,\varepsilon')$ is obtained
	from the disorder-averaged bubble diagram
(Fig.~[\ref{self_energy}(b)]) as
	\begin{equation}
	\begin{aligned}
	K_n^{(0)}{}&	(\varepsilon,\varepsilon')
=
	\sum_{\beta,\gamma=\pm}
	\frac{\beta\gamma}{(2\pi i)^2}
	\\
	&\times
	\int\frac{dk_z}{2\pi\ell_B^2}
	\mathrm{Tr}\left[
	v_x G^\beta_\eta(\varepsilon,k_z)
	v_y G^\gamma_\eta(\varepsilon',k_z)
	\right].
	\end{aligned}
	\label{eq:kernel_m1}
	\end{equation}
	Figure~[\ref{self_energy}(c)] shows the four retarded-advanced combinations. The bare velocity vertices $v_i=\hbar^{-1}\partial H/\partial k_i$ ($i=x,y$) are
	\begin{equation}
	\begin{aligned}
	v_x={}&
	\nu_m
	\left[
	|\uparrow\rangle\langle\downarrow|
	\otimes a^{m-1}
	+
	|\downarrow\rangle\langle\uparrow|
	\otimes (a^\dagger)^{m-1}
	\right]
	\end{aligned}
	\label{eq:vx_operator}
	\end{equation}\vspace{-1mm}
	and
	\begin{equation}
	\begin{aligned}
	v_y={}
	i\nu_m
	\left[
	-|\uparrow\rangle\langle\downarrow|
	\otimes a^{m-1}
	+
	|\downarrow\rangle\langle\uparrow|
	\otimes (a^\dagger)^{m-1}
	\right]
	\end{aligned}
	\label{eq:vy_operator}
	\end{equation}
	where $\nu_m=m\mathcal{A}(\sqrt{2}/\ell_B)^{m-1}/\hbar$. The off-diagonal elements couple pseudospin transitions
	to Landau-orbital index changes of magnitude $m-1$.
	For $m=1$, $a^{m-1}=(a^\dagger)^{m-1}=1$,
	so that pseudospin transitions preserve the orbital
	index, with $v_x\propto\sigma_x$ and
	$v_y\propto\sigma_y$, permitting the conventional
	pseudospin trace in Eq.~\eqref{eq:kernel_m1}.
	For $m>1$, the ladder operators act nontrivially
	on Landau orbitals~\cite{graphene Hall,Sun2017},
	precluding a pseudospin trace alone.
	We therefore project the kernel onto the combined basis:
	\begin{equation}
	\begin{aligned}
	\sum_{n} K_n^{(0)}
	({}&\varepsilon,\varepsilon')
	=
	\sum_{\beta,\gamma=\pm1}
	\frac{\beta\gamma}{(2\pi i)^2}
	\int\frac{dk_z}{2\pi\ell_B^2}
	\\
	&\times
	\Big[
	\langle\uparrow,n-m|
	v_xG^\beta_\eta v_yG^\gamma_\eta
	|\uparrow,n-m\rangle
	\\
	&\qquad+
	\langle\downarrow,n|
	v_xG^\beta_\eta v_yG^\gamma_\eta
	|\downarrow,n\rangle
	\Big].
	\end{aligned}
	\label{eq:projected_kernel}
	\end{equation}
	These projections explicitly resolve the action of the current vertices, separating the response into bulk-bulk, bulk-chiral channels and retaining their orbital content. The bare correlation kernels for the untilted case \cite{Mukherjee2018} are derived in Appendix~[\ref{AppenB}]. As a consistency check, Appendix~[\ref{AppenE}] demonstrates that for $m=1$, the kernel reproduces the conventional Laguerre-polynomial result, validating the Green's-function mapping in Appendix~[\ref{AppenA_Sub2}].\\
	
\begin{figure}[b]
		\centering
		
		\resizebox{\columnwidth}{!}{%
			\begin{tikzpicture}[
			line width=0.65pt,
			every node/.style={font=\scriptsize}
			]
			
			% =========================================================
			% (a)
			% =========================================================
			\node at (0,3.35)
			{\fontsize{14}{16}\selectfont (a)};
			
			% Equation
			\node at (1.5,3.35)
			{\fontsize{14}{16}\selectfont
				$\mathcal{K}_n^{\mathcal{J}}(\varepsilon,\varepsilon')$};
			
			% Equal sign
			\node at (3,3.35)
			{\fontsize{14}{16}\selectfont $=$};
			% =====================================================
			% Loop + dressed vertex
			% =====================================================
			
			\begin{scope}[shift={(3.55,3.35)}, scale=0.75]
			
			% Upper half of loop + arrow ON line
			\draw[
			postaction={
				decorate,
				decoration={
					markings,
					mark=at position 0.55 with {\arrow{>}}
				}
			}
			]
			(0,0)
			.. controls (0.55,0.55) and (1.25,0.55) ..
			(1.75,0.42);
			
			% Lower half of loop + arrow ON line
			\draw[
			postaction={
				decorate,
				decoration={
					markings,
					mark=at position 0.55 with {\arrow{>}}
				}
			}
			]
			(1.75,-0.42)
			.. controls (1.25,-0.55) and (0.55,-0.55) ..
			(0,0);
			
			% Vertical connection
			\draw
			(1.75,-0.42) -- (1.75,0.42);
			
			% Hatched triangular vertex
			\fill[pattern=crosshatch]
			(1.75,-0.42) --
			(1.75,0.42) --
			(2.55,0) --
			cycle;
			
			\draw
			(1.75,-0.42) --
			(1.75,0.42) --
			(2.55,0) --
			cycle;
			
			% Filled junction points
			\fill (1.75,-0.42) circle (0.065);
			\fill (1.75,0.42) circle (0.065);
			
			% Open points
			\draw[fill=white]
			(0,0) circle (0.06);
			
			\draw[fill=white]
			(2.55,0) circle (0.06);
			
			\end{scope}

			% =========================================================
			% (b)
			% =========================================================
			
			\node at (0,1.65)
			{\fontsize{14}{18}\selectfont (b)};
			
			% Bare vertex
			\begin{scope}[shift={(0.75,1.65)}]
			
			\fill[pattern=crosshatch]
			(0,-0.42) -- (0,0.42) -- (0.78,0) -- cycle;
			
			\draw
			(0,-0.42) -- (0,0.42) -- (0.78,0) -- cycle;
			
			% Filled base points
			\fill (0,-0.42) circle (0.065);
			\fill (0,0.42) circle (0.065);

			% Open tip
			\draw[fill=white]
			(0.78,0) circle (0.055);
			
			\end{scope}
			
			% Equal sign
			\node at (1.90,1.65) {$=$};
			
			% Open circle
			\draw[fill=white]
			(2.35,1.65) circle (0.055);
			
			% Plus sign
			\node at (2.75,1.65) {$+$};

			% =====================================================
			% Dressed vertex construction
			% =====================================================
			
			\begin{scope}[shift={(3.10,1.65)}]
			
			% Dressed propagator block
			\fill[pattern=crosshatch]
			(0,-0.42) rectangle (0.58,0.42);
			
			\draw
			(0,-0.42) rectangle (0.58,0.42);
			
			% Filled points
			\fill (0,-0.42) circle (0.065);
			\fill (0,0.42) circle (0.065);
			\fill (0.58,0.42) circle (0.065);
			\fill (0.58,-0.42) circle (0.065);
			
			% =====================================================
			% Propagator lines with arrows ON the lines
			% =====================================================
			
			\draw[
			postaction={
				decorate,
				decoration={
					markings,
					mark=at position 0.55 with {\arrow{>}}
				}
			}
			]
			(0.58,0.42) -- (1.45,0.42);
			
			\draw[
			postaction={
				decorate,
				decoration={
					markings,
					mark=at position 0.55 with {\arrow{<}}
				}
			}
			]
			(1.45,-0.42) -- (0.58,-0.42);
			
			% =====================================================
			% Triangular vertex
			% =====================================================
			
			\fill[pattern=crosshatch]
			(1.45,-0.42) --
			(1.45,0.42) --
			(2.23,0) --
			cycle;
			
			\draw
			(1.45,-0.42) --
			(1.45,0.42) --
			(2.23,0) --
			cycle;
			
			% Filled junction points
			\fill (1.45,-0.42) circle (0.065);
			\fill (1.45,0.42) circle (0.065);
			
			% Open tip
			\draw[fill=white]
			(2.23,0) circle (0.055);
			
			\end{scope}
			% =====================================================
			% Labels below each diagram
			% =====================================================
			
			% Below bare vertex
			\node at (1.3,0.75)
			{\fontsize{12}{14}\selectfont
				$\Gamma_y^{\beta\gamma}$};
			
			% Below open dot / bare vertex contribution
			\node at (2.35,0.75)
			{\fontsize{12}{14}\selectfont
				$v_y$};
			
			% Below dressed vertex
			\node at (4.20,0.75)
			{\fontsize{12}{14}\selectfont
				$\delta\Gamma_y^{\beta\gamma}$};
			
			% =========================================================
			% (c)
			% =========================================================
			
			\node at (0,-0.05)
			{\fontsize{14}{16}\selectfont(c)};
			
			% =====================================================
			% First dressed loop
			% =====================================================
			
			\begin{scope}[shift={(0.35,-0.95)}]
			\dressedloop{G_\eta^{1}(\varepsilon, k_z)}{G_\eta^{1}(\varepsilon', k_z)}
			\end{scope}
			
			\node at (3.15,-0.95) {$-$};
			
			% =====================================================
			% Second dressed loop
			% =====================================================
			
			\begin{scope}[shift={(3.45,-0.95)}]
			\dressedloop{G_\eta^{1}(\varepsilon,  k_z)}{G_\eta^{-1}(\varepsilon',  k_z)}
			\end{scope}
			
			\node at (6.25,-0.95) {$-$};
			
			% =====================================================
			% Third dressed loop
			% =====================================================
			
			\begin{scope}[shift={(6.55,-0.95)}]
			\dressedloop{G_\eta^{-1}(\varepsilon,  k_z)}{G_\eta^{1}(\varepsilon',  k_z)}
			\end{scope}
			
			\node at (9.35,-0.95) {$+$};
			
			% =====================================================
			% Fourth dressed loop
			% =====================================================
			
			\begin{scope}[shift={(9.65,-0.95)}]
			\dressedloop{G_\eta^{-1}(\varepsilon,  k_z)}{G_\eta^{-1}(\varepsilon',  k_z)}
			\end{scope}
			
			\end{tikzpicture}%
		}\caption{Diagrammatic representation of the Bethe-Salpeter vertex
			correction. (a) Kernel $\mathcal{K}_n^{\mathcal{J}}(\varepsilon,\varepsilon')$
			with dressed Green's functions and vertex.
			(b) Vertex decomposition into the bare velocity $v_y$
			and correction $\delta\Gamma_y^{\beta\gamma}$.
			(c) Four Green's-function combinations for
			$\beta,\gamma=\pm1$.}
		\label{fig:vertex_kernel}
	\end{figure}
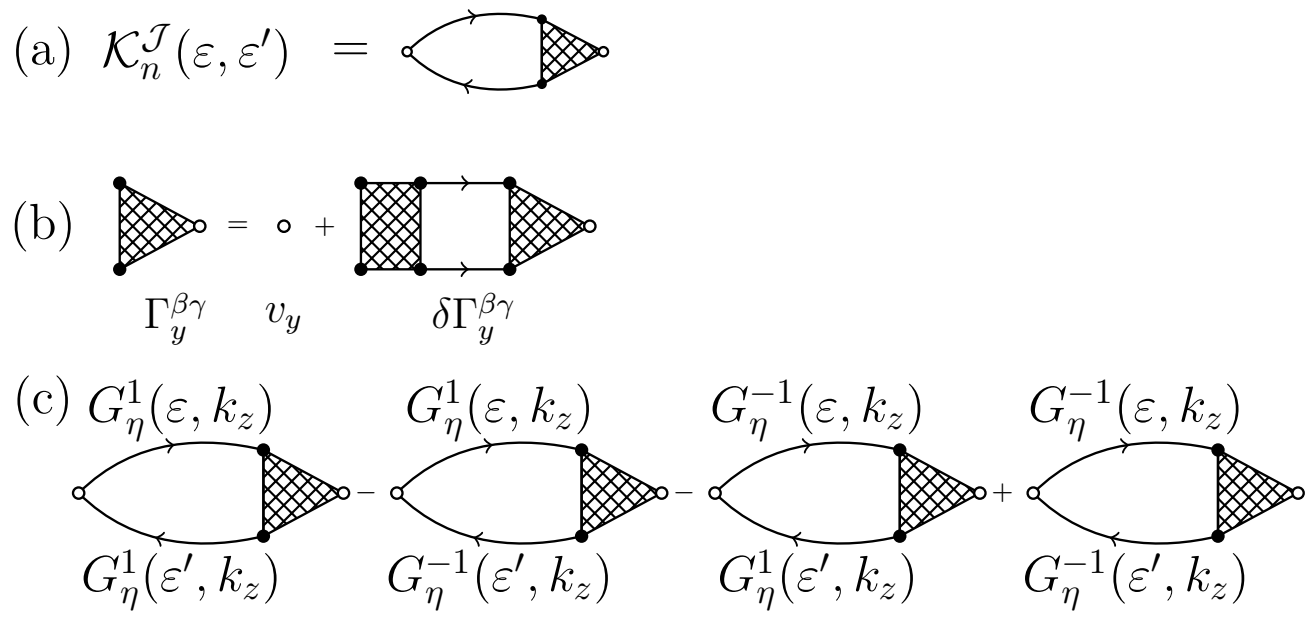

	\textit{Bethe-Salpeter Vertex Kernel in the Operator Representation}:
	Beyond self-energy broadening $(1/2\tau_q)$, impurity scattering renormalizes light-matter coupling through the dressed current vertex $\Gamma_y$ (Eq.~\eqref{eq:gamma_definition} and Fig.~[\ref{fig:vertex_kernel}(a)]). For scalar disorder, the correlator
	$\left\langle
	V_{\mathbf q}^{s}\otimes V_{-\mathbf q}^{s}
	\right\rangle_{\mathrm{dis}}
	=
	\mathcal{J}\,
	\sigma_0\otimes\sigma_0 ,
	\label{eq:scalar_disorder_correlator}$
	is proportional to the pseudospin identity. Figure~[\ref{fig:vertex_kernel}(b)] decomposes the dressed vertex into the bare velocity and impurity correction. Retaining the first impurity-ladder insertion of the Bethe-Salpeter equation~\cite{PseudoSpin2021} gives
	\begin{equation}
	\begin{aligned}
	\Gamma_y^{\beta\gamma}(\varepsilon,\varepsilon')
	={}&
	v_y
	+
	\int\frac{dq_z}{2\pi\ell_B^2}
	\left\langle
	V_{\mathbf q}^{s}\otimes V_{-\mathbf q}^{s}
	\right\rangle_{\mathrm{dis}}
	\\
	&\times
	G^{\beta}_\eta(\varepsilon,q_z)\,
	v_y\,
	G^{\gamma}_\eta(\varepsilon',q_z)
	\end{aligned}
	\label{eq:gamma_definition}
	\end{equation}
	% =========================================================
	% DRESSED LOOP
	% =========================================================

	\vspace{-6pt}
	We evaluate Eq.~(15) by projecting \(G^\beta_\eta v_yG^\gamma_\eta\) onto the combined pseudospin-Landau-orbital basis. The off-diagonal components of the bare current vertex contain the ladder operators \(a^{m-1}\) and \((a^\dagger)^{m-1}\), which respectively lower and raise the Landau-orbital index by \(m-1\). Consequently, the pseudospin-flip processes \(\ket{\downarrow}\to\ket{\uparrow}\) and \(\ket{\uparrow}\to\ket{\downarrow}\) connect the orbital states \(\phi_n\to\phi_{n'-m}\) and \(\phi_{n-m}\to\phi_{n'}\), respectively. Combining these orbital-index changes with the selection rule \(\delta_{n',n\pm1}\), we find that the allowed transitions satisfy
		\[
		\begin{aligned}
		N'-N&=-(m-1), &&\ket{\downarrow}\to\ket{\uparrow},\\
		N'-N&=+(m-1), &&\ket{\uparrow}\to\ket{\downarrow},
		\end{aligned}
		\]
where \(N\in\{n,n-m\}\) and \(N'\in\{n',n'-m\}\) denote the initial and final Landau-orbital indices, respectively. We retain only these orbital projections when evaluating the matrix elements of \(G^\beta_\eta v_yG^\gamma_\eta\). In the single-Weyl limit (\(m=1\)), both transitions conserve the orbital index while allowing pseudospin flips.
%	We evaluate Eq.~\eqref{eq:gamma_definition} by projecting \(G^\beta_\eta v_yG^\gamma_\eta\) onto the combined pseudospin–Landau-orbital basis. The off-diagonal components of the bare current vertex contain the ladder operators \(a^{m-1}\) and \((a^\dagger)^{m-1}\), which respectively lower and raise the Landau-orbital index by \(m-1\). Consequently, pseudospin-flip processes, \(\ket{\downarrow}\to\ket{\uparrow}\) and \(\ket{\uparrow}\to\ket{\downarrow}\), connect the corresponding orbital states \(\phi_n\to\phi_{n'-m}\) and \(\phi_{n-m}\to\phi_{n'}\), respectively. Combining these orbital-index changes with the selection rule \(\delta_{n',n\pm1}\), we obtain the Landau-orbital transition rule
%	\(
%	N'=N\pm(m-1),
%	\)
%	where \(N\in\{n,n-m\}\) and \(N'\in\{n',n'-m\}\) denote the initial and final Landau-orbital indices, respectively.
%	We therefore retain only the corresponding orbital
%	projections when evaluating the matrix elements of
%	$G^\beta_\eta v_yG^\gamma_\eta$.
%	For $m=1$, this constraint reduces to orbital-index
%	conservation while allowing pseudospin transitions.
	The explicit matrix evaluation is provided in
	Appendix~[\ref{AppenC}]. Momentum integration yields the projected first-order
	vertex corrections for the bulk-bulk (BB) and
	bulk-chiral (BC) channels as
	\begin{equation}
	\delta\Gamma_y^{\beta\gamma}
	=
	-\frac{2i\mathcal J}{\pi\ell_B^2}
	\begin{cases}
	\begin{aligned}
	&[b^{\beta\gamma}
	|\uparrow\rangle\langle\downarrow|
	\otimes a^{m-1}\\
	&-a^{\beta\gamma}
	|\downarrow\rangle\langle\uparrow|
	\otimes(a^\dagger)^{m-1}],
	\end{aligned}
	& \mathrm{BB},\\[6pt]
	b_{\rm BC}^{\beta\gamma}
	|\uparrow\rangle\langle\downarrow|
	\otimes a^{m-1},
	& \mathrm{BC}.
	\end{cases}
	\label{eq:deltaGamma_operator}
	\end{equation}
	Here, $a^{\beta\gamma}$, $b^{\beta\gamma} $ and $b_{\rm BC}^{\beta\gamma}$
	quantify the renormalization factor of the corresponding
	vertex components, and $\mathcal J$ denotes the
	disorder strength.
	 The correction preserves the bare velocity's ($v_y$) operator structure.  Replacing $v_y$ by the dressed vertex $\Gamma_y^{\beta\gamma}$ (Fig.~[\ref{fig:vertex_kernel}(b)]), we obtain the
	vertex-corrected correlation kernel as
	\begin{eqnarray}
	\begin{aligned}
	\sum_{n}\mathcal{K}_n^\mathcal{J}&(\varepsilon,\varepsilon')
	=
	\sum_{\beta,\gamma=\pm1}
	\frac{\beta\gamma}{(2\pi i)^2}
	\frac{1}{2\pi\ell_B^2}\int{dk_z}
	\\
	&\times
	\big[
	\langle\uparrow,n-m|
	v_xG^\beta_\eta
	\Gamma_y^{\beta\gamma}
	G^\gamma_\eta
	|\uparrow,n-m\rangle
	\\
	&+
	\langle\downarrow,n|
	v_xG^\beta_\eta
	\Gamma_y^{\beta\gamma}
	G^\gamma_\eta
	|\downarrow,n\rangle
	\big].
	\end{aligned}
	\label{eq:vertex_corrected_kernel}
	\end{eqnarray}
Figure~[\ref{fig:vertex_kernel}(c)] illustrates the four
$\beta,\gamma$ combinations. The vertex-corrected
conductivity follows from Eq.~\eqref{Optical_conductivity}
upon replacing $K_n^{(0)}$ with $\mathcal K_n^{\mathcal J}$
in Eq.~\eqref{eq:vertex_corrected_kernel}.
The explicit derivations of the projected vertex
corrections and corresponding kernels for the
bulk-bulk and bulk-chiral channels are presented in
Appendix~[\ref{AppenC}]. In the untilted limit, the
$n$-independent chiral Landau-level energies preclude
finite-energy chiral-chiral optical transitions.
Beyond the specific Hamiltonian in
Eq.~\eqref{eq:Hamiltonian}, this operator construction
provides a route to resolving channel-dependent disorder
renormalization in Landau-quantized systems with
higher-order momentum dependence.\\
	{\textit{Application to tilted Multi-Weyl Semimetals}}:
	We now specialize the framework to a tilted, disordered multi-Weyl
	semimetal. The tilt is introduced through $
	H_{\rm tilt}
	=
	\hbar t_{\parallel}(k_x^2+k_y^2)\sigma_0
	+
	\hbar t_z\left(k_z+\eta\frac{Q}{2}\right)\sigma_0,$\,
	so that $H=H_0+H_{\rm tilt}$. Here $t_\parallel$ and $t_z$ characterize the
	quadratic in-plane and linear longitudinal tilts,
	respectively. In the Landau basis, the full Hamiltonian
	therefore takes the form $
	H
	=
	H_0+
	\left[
	\hbar t_z\left(k_z+\eta\frac{Q}{2}\right)
	+
	\mathcal{T}_{\parallel}(2a^\dagger a+1)
	\right]\sigma_0,$
	where $
	\mathcal{T}_{\parallel}
	=
	{\hbar t_{\parallel}}/{\ell_B^2}$. For the bulk sector ($n\geq m$), the two branches
	can be written as $
	\mathcal E_{\eta,n,s}^{\mathcal B}(k_z)
	=
	A_n(k_z)+s\,\Lambda_n^m(k_z),
	s=\pm1,$ where $
	A_n(k_z)
	=
	\hbar t_z\left(k_z+\eta\frac{Q}{2}\right)
	+
	(2n-m+1)\mathcal{T}_{\parallel}$
	and $
	\Lambda_n^m(k_z)
	=
	\sqrt{
		\left[
		-m\mathcal{T}_{\parallel}
		+\hbar\eta v_z
		\left(k_z+\eta\frac{Q}{2}\right)
		\right]^2
		+
		\tilde{\mathcal A}_m^{\,2}
		\frac{n!}{(n-m)!}
	}.$
	For the chiral sector ($n<m$), the corresponding energies are
	$
	\mathcal E_{\eta,n}^{\rm ch}(k_z)
	=
	\hbar(-\eta v_z+t_z)
	\left(k_z+\eta\frac{Q}{2}\right)
	+
	(2n+1)\mathcal{T}_{\parallel}.
	$
	The $n$-dependent in-plane tilt lifts the chiral-level degeneracy, allowing finite-energy chiral-chiral transitions absent without tilt. Following the derivation in Appendix~[\ref{Appen_A}],
	we extend the formulation to the
	tilted system and obtain the disorder-dressed
	Green's function at node $\eta$ as
	\begin{equation}
\mathcal{G}_\eta^\beta(\varepsilon,k_z)
	=
	2i\sum_{n=0}^{\infty}
	\frac{\mathcal D_n^\beta(\varepsilon,k_z)}
	{\mathcal N_n^\beta(\varepsilon,k_z)}
	\label{eq:tilted_green_function}
	\end{equation} The corresponding denominator
	is
	\begin{equation}
	\mathcal N_n^\beta(\varepsilon,k_z)=
	\begin{cases}
	\begin{aligned}
	&\bigl(\varepsilon_\beta-A_n(k_z)\bigr)^2\\
	&\qquad-\Lambda_n^m(k_z)^2,
	\end{aligned}
	& n\geq m,\\[4pt]
	\varepsilon_\beta^2-\mathcal E_{\eta,n}^{\rm ch}(k_z)^2,
	& n<m
	\end{cases}
	\label{eq:tilted_denominator}
	\end{equation}
 The numerators for the two sectors are
	\begin{equation}
	\mathcal D_n^\beta(\varepsilon,k_z)=
	\begin{cases}
	\mathcal D_{n\geq m}^{\beta}(\varepsilon,k_z) & \\
	\mathcal D_{n<m}^{\beta}(\varepsilon,k_z) &
	\end{cases}
	\end{equation}with
	\begin{equation*}
	\begin{aligned}
	&\mathcal{D}_{n\ge m}^{\beta}(\varepsilon,k_z)
	=
	\Big[
	\varepsilon_{\beta}
	+\hbar(-\eta v_z+t_z)\!\left(k_z+\eta\frac{Q}{2}\right)\\&+\mathcal{T}_\parallel(-1)^m(2n+1)
	\Big]
	|\downarrow,n\rangle\langle\downarrow, n|
	\\&+(-1)^m
	\Big[
	\varepsilon_{\beta}
	+\hbar (\eta v_z+t_z)\!\left(k_z+\eta\frac{Q}{2}\right)\\&+ \mathcal{T}_\parallel \bigl[2(n-m)+1\bigr]
	\Big]
	|\uparrow,n-m\rangle\langle\uparrow, n-m|
	\\&+
	\tilde{\mathcal A}_m (-2)^m
	\Big[
	|\downarrow,n\rangle\langle\uparrow, n-m|
	+
	|\uparrow,n-m\rangle\langle\downarrow, n|
	\Big]
	\end{aligned}
	\end{equation*}
	and
	\begin{equation*}
	\begin{aligned}
	&\mathcal{D}_{n<m}^{\beta}(\varepsilon,k_z)
	=
	\Big[
	\varepsilon_{\beta}
	+\hbar (-\eta v_z+t_z)\!\left(k_z+\eta\frac{Q}{2}\right)\\&+(2n+1)\mathcal{T}_\parallel
	\Big]|\downarrow,n\rangle\langle\downarrow, n|
	\end{aligned}
	\end{equation*}
 This representation therefore provides a direct
	starting point for resolving the tilt-induced modification of the
	optical transition channels within the same operator framework.
		\begin{figure}	[t]	\includegraphics[width=75.5mm,height=75.5mm]{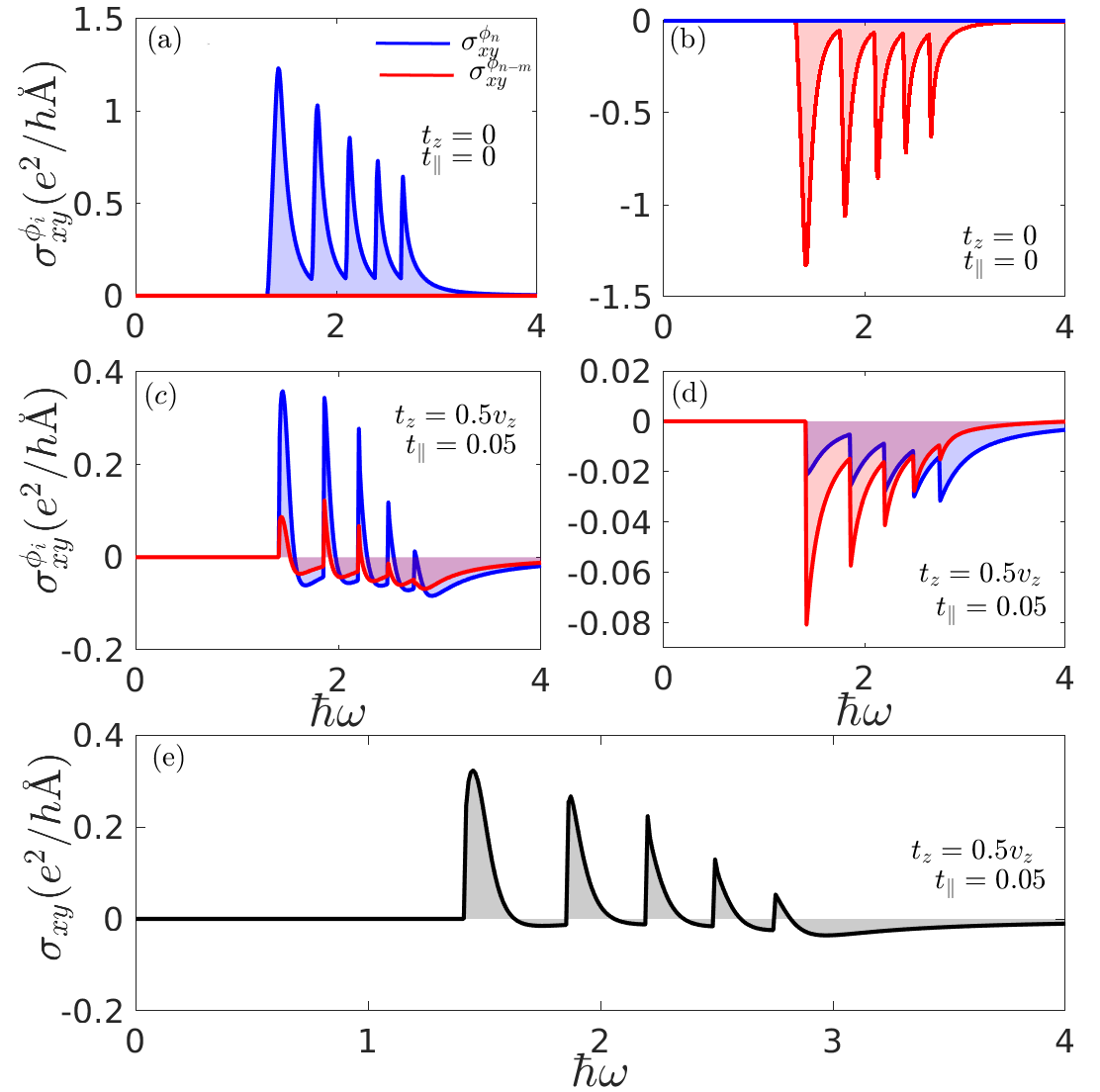}	
		\caption{
			Orbital-resolved bulk-bulk (BB) optical Hall conductivity
			of a Landau-quantized single-Weyl semimetal ($m=1$).
			Blue and red curves denote the $\phi_n$ and $\phi_{n-m}$
			contributions, respectively.
			(a), (b) Untilted $n\rightarrow n+1$ and
			$n\rightarrow n-1$ transitions selectively probe
			$\phi_n$ and $\phi_{n-m}$, respectively.
			(c), (d) Tilt activates both orbital channels.
			(e) Total self-energy-corrected BB response with tilt.		}
		\label{Fig1}
	\end{figure}
	
	\textit{Orbital-resolved Optical selection rule}:
	Having established the generalized operator framework, we now apply it to
	the magneto-optical Hall response of a disorder induced tilted multi-Weyl semimetal. In the
	Landau basis, the \(x\)- and \(y\)-components of the velocity matrix take the form
	\begin{equation}
	\begin{aligned}
	v_x={}&
	\nu_{\rm tilt}
	\left(
	|\uparrow\rangle\langle\uparrow|
	+
	|\downarrow\rangle\langle\downarrow|
	\right)
	\otimes(a+a^\dagger)
	\\
	&+
	\nu_m
	\left[
	|\uparrow\rangle\langle\downarrow|
	\otimes a^{m-1}
	+
	|\downarrow\rangle\langle\uparrow|
	\otimes(a^\dagger)^{m-1}
	\right]
	\end{aligned}
	\label{eq:vx_operator_1}
	\end{equation}
	and\vspace{-3mm}\begin{equation}
	\begin{aligned}
	v_y{}&=
	i\nu_{\rm tilt}
	\left(
	|\uparrow\rangle\langle\uparrow|
	+
	|\downarrow\rangle\langle\downarrow|
	\right)
	\otimes(a-a^\dagger)
	\\
	&+
	i\nu_m
	\left[
	-|\uparrow\rangle\langle\downarrow|
	\otimes a^{m-1}
	+
	|\downarrow\rangle\langle\uparrow|
	\otimes(a^\dagger)^{m-1}
	\right],
	\end{aligned}
	\label{eq:vy_operator_1}
	\end{equation}
	where $
	\nu_{\rm tilt}={\sqrt{2}\,t_{\parallel}}/{\ell_B}.$
	Using these vertices in the projected kernel of
	Eq.~\eqref{eq:projected_kernel}, the optical response
	separates into bulk-bulk (BB), bulk-chiral (BC),
	and chiral-chiral (CC) channels,
	$\sum_n K_n^{(0)}
	=
	\sum_n(K_n^{\rm BB(0)}+K_n^{\rm BC(0)}
	+K_n^{\rm CC(0)})$.
	For the BB sector, the pseudospin-Landau-orbital
	representation further allows us to resolve the
	correlation kernel into contributions from the two
	Landau-orbital components $\phi_n$ and $\phi_{n-m}$,
	$K_n^{\rm BB(0)}
	=
	K_{n,\phi_n}^{\rm BB(0)}
	+
	K_{n,\phi_{n-m}}^{\rm BB(0)}$,
	yielding the corresponding orbital-resolved optical
	Hall conductivities,
	$\sigma_{xy}^{n}(\omega)
	=
	\sigma_{xy}^{\phi_n}(\omega)
	+
	\sigma_{xy}^{\phi_{n-m}}(\omega)$. In the untilted limit, $t_\parallel=t_z=0$, the
	projected velocity matrix elements recover the
	conventional optical selection rule $\Delta n=\pm1$.
	For the untilted single-Weyl system ($m=1$), our
	orbital-resolved formulation uncovers an additional
	optical selectivity within this conventional rule:
	each allowed transition direction selectively probes
	a distinct Landau-orbital component, as evidenced by
	the following projected matrix elements:
	\begin{equation}
	\begin{alignedat}{2}
	\Delta n=+1:\quad
	&\langle\downarrow,n|v_xG^\beta_\eta v_yG^\gamma_\eta
	|\downarrow,n\rangle &&\neq 0,\\
	&\langle\uparrow,n-m|v_xG^\beta_\eta v_yG^\gamma_\eta
	|\uparrow,n-m\rangle &&=0,\\[2mm]
	\Delta n=-1:\quad
	&\langle\uparrow,n-m|v_xG^\beta_\eta v_yG^\gamma_\eta
	|\uparrow,n-m\rangle &&\neq 0,\\
	&\langle\downarrow,n|v_xG^\beta_\eta v_yG^\gamma_\eta
	|\downarrow,n\rangle &&=0.
	\end{alignedat}
	\label{eq:orbital_selectivity}
	\end{equation}
	Thus, the transition directions select distinct orbital projections: $|\downarrow,n\rangle$ for $\Delta n=+1$ and $|\uparrow,n-m\rangle$ for $\Delta n=-1$. Beyond the Landau-index change, the selection rule resolves the internal orbital sector probed by light, information not explicit in the conventional trace. Appendix~[\ref{AppenB_Sub1}] derives the orbital-resolved BB kernels and Table~\ref{tab:parameters} of Appendix~[\ref{AppenF}] lists the numerical parameters.
	
Fig.~[\ref{Fig1}(a,b)] illustrates this selectivity
through the untilted orbital conductivities
$\sigma_{xy}^{\phi_i}$.
As analytically established in Appendix~[\ref{AppenD_Sub1}],
finite in-plane tilt activates the previously forbidden
orbital channels without altering the selection rule
$\Delta n=\pm1$, as shown in Fig.~[\ref{Fig1}(c,d)],
while the initially allowed channels remain dominant.
In particular, the $|\downarrow,n\rangle$ channel
associated with $\Delta n=+1$ dominates the total
Hall response for the parameters considered.
Fig.~[\ref{Fig1}(e)] shows the combined
self-energy-corrected conductivity.
	\begin{figure}	[t]	\includegraphics[width=75.5mm,height=75.5mm]{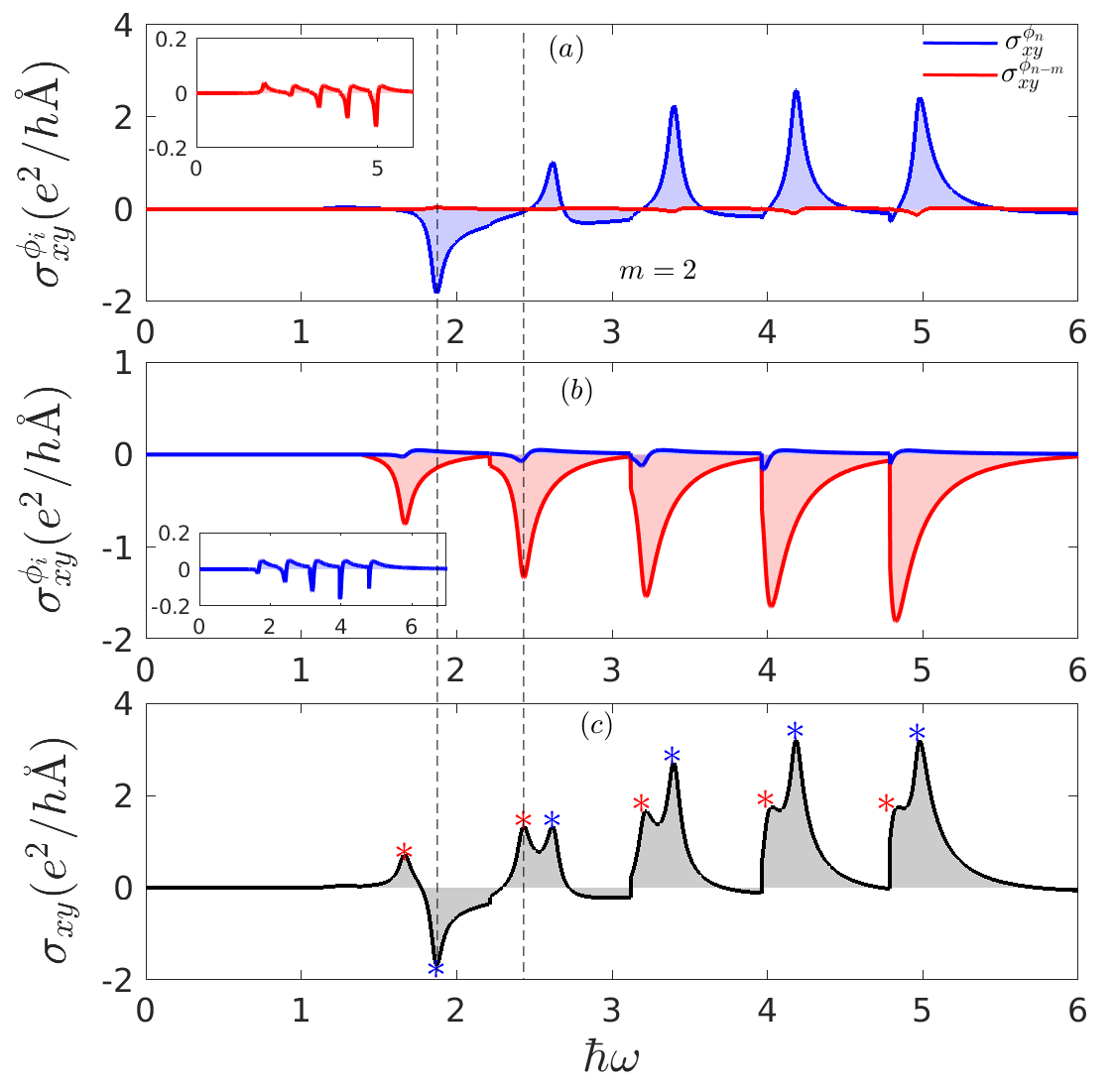}	
		\caption{
			Orbital-resolved and total optical Hall conductivity of a
			double-Weyl semimetal ($m=2$).
			(a), (b) $n\rightarrow n+1$ and $n\rightarrow n-1$
			transitions, dominated by the $\phi_n$ and $\phi_{n-m}$
			orbital channels, respectively; The insets show the corresponding subdominant
			orbital contributions.
			(c) Total self-energy-corrected response combining both
			orbital channels [Eq.~\eqref{Optical_conductivity}].
			Blue and red asterisks identify orbital-dominated
			resonances and their underlying Landau-level transitions.
		}\label{Fig2}
	\end{figure}

    Beyond the single-Weyl limit, the double-Weyl results ($m=2$) in
   Figs.~[\ref{Fig2}(a,b)] demonstrate that the orbital
   selectivity persists,
   despite the higher-order momentum dependence of the
  Hamiltonian. The $\Delta n=+1$ and $\Delta n=-1$
  transitions remain dominated by the $\phi_n$ and
  $\phi_{n-m}$ orbital channels, respectively, while
    the complementary contributions remain subdominant
  (insets). In the combined conductivity [Fig.~\ref{Fig2}(c)],
  blue and red asterisks identify the resonances
  associated with the respective orbital-selective
  transitions. Thus, the orbital-resolved
  representation enables the microscopic identification
  of individual optical resonances even in systems
 with higher-order momentum Hamiltonians.
	
	Unlike the two-component BB projection, the projection onto chiral levels contains only $\langle\downarrow,n|v_xG^\beta_\eta v_yG^\gamma_\eta|\downarrow,n\rangle$; the complementary $\langle\uparrow,n-m|v_xG^\beta_\eta v_yG^\gamma_\eta|\uparrow,n-m\rangle$ channel is absent because chiral eigenstates are fully $\downarrow$-polarized. The chiral-sector projection therefore remains single-component irrespective of transition direction. BC and CC correlation kernels are derived in
	Appendix~[\ref{AppenD}].
	\begin{figure}	[t]	\includegraphics[width=75.5mm,height=75.5mm]{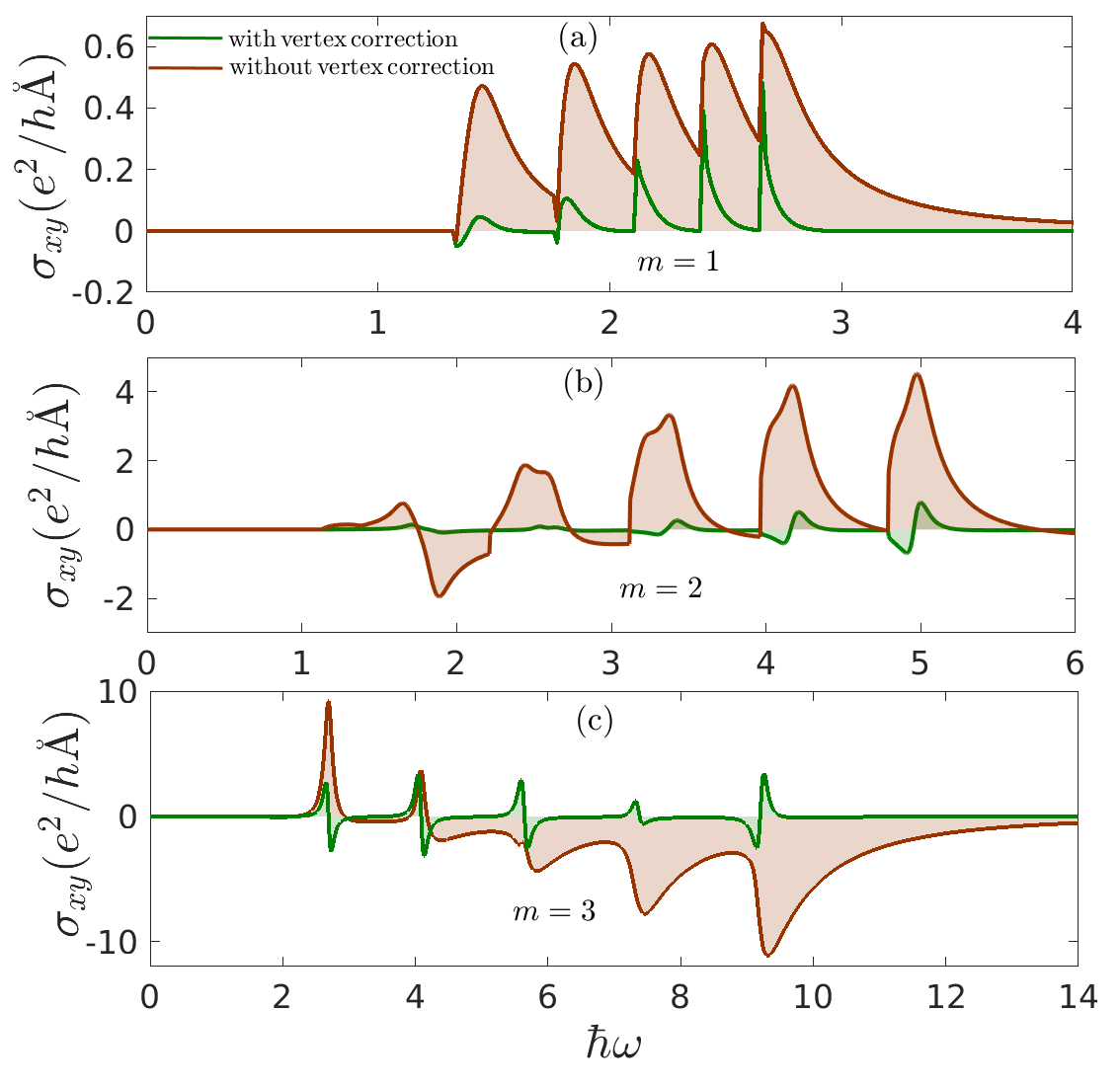}	\caption{
			\label{fig:BB_vertex}
			Bulk-bulk contribution to the optical Hall conductivity
			for (a) $m=1$, (b) $m=2$, and (c) $m=3$.
			The green and brown curves denote the responses with and without
			Bethe-Salpeter vertex correction, respectively. The vertex correction
			strongly suppresses the bulk-bulk optical response for all three
			topological charges. }\end{figure}\\
		
	{\textit{Channel-selective vertex renormalization}}:
	The first impurity-ladder insertion follows from the
	projected $G^\beta_\eta v_yG^\gamma_\eta$ matrix elements
	in Eq.~\eqref{eq:gamma_definition}. The explicit
	derivations of the vertex-corrected correlation kernels
	for the untilted and tilted systems are presented in
	Appendices~[\ref{AppenC} \& \ref{AppenD}], respectively. For bulk states, the coexistence of $|\uparrow\rangle\otimes|\phi_{n-m}\rangle$ and $|\downarrow\rangle\otimes|\phi_n\rangle$ permits finite ladder corrections. The BB response is suppressed by a correction of order $\mathcal J$ (Fig.~[\ref{fig:BB_vertex}]), linking its renormalization to disorder strength.
	
\begin{figure}	[t]	\includegraphics[width=70.5mm,height=70.5mm]{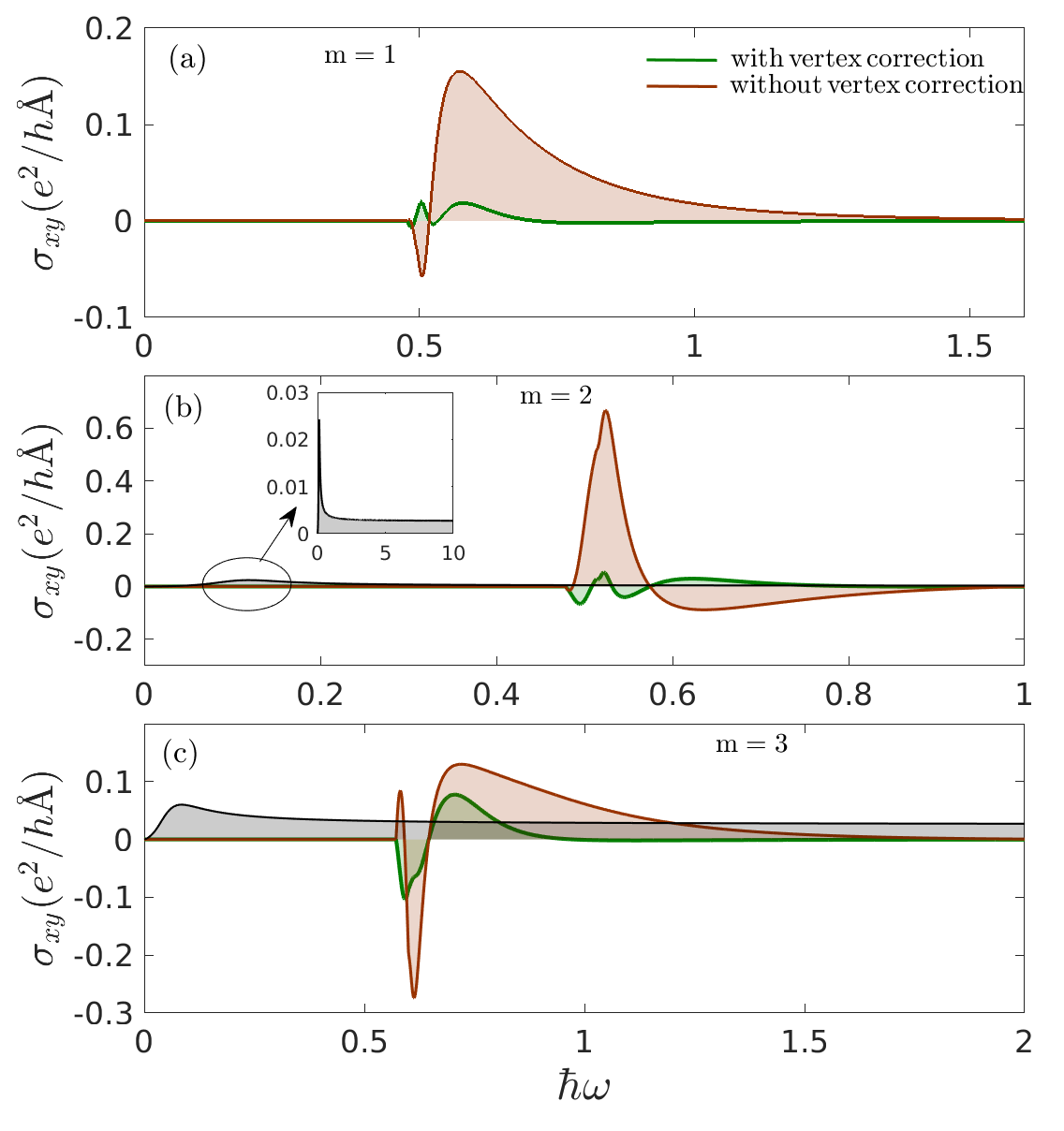}		\caption{\label{fig:BC_vertex}
			Bulk-chiral (BC) and chiral-chiral (CC) contributions to
			the optical Hall conductivity for (a) $m=1$, (b) $m=2$,
			and (c) $m=3$. The vertex correction strongly suppresses
			the BC response, leaving the CC channel unchanged.
			The black curves highlight the tilt-induced CC resonance
			near $\hbar\omega\simeq2\mathcal{T}_\parallel$,
			absent for $m=1$.}\end{figure}

For chiral states, only $|\downarrow\rangle\otimes
|\phi_n\rangle$ is present in both the untilted
and tilted systems. The absence of the complementary
pseudospin component prohibits the pseudospin-flip
processes encoded in the projected impurity-ladder
insertion, yielding $\delta\Gamma_y^{\rm CC}=0$.
Consequently, despite disorder-induced spectral
broadening, the incident photons couple to the
chiral electrons through their bare velocity
vertices, as if the light-matter coupling were
unaffected by impurity scattering at this order.
Fig.~[\ref{fig:BC_vertex}] shows that the BC response
is suppressed at order $\mathcal J$, whereas the
tilt-induced CC resonance near
$\hbar\omega\simeq2\mathcal T_{\parallel}$ remains
unchanged under the projected first-order
impurity-ladder correction. This contrast between
bulk-involving and CC transitions reflects the
restricted chiral pseudospin-Landau-orbital structure
and provides an optical signature of chiral Landau
levels.
		
	\textit{In conclusion}, we have established a general operator framework for describing disorder-induced self-energy and vertex corrections in Landau-quantized systems with higher-order momentum Hamiltonians. By retaining the full pseudospin-Landau-orbital structure of the Green's functions and current vertices, this framework incorporates the Landau-level ladder operators directly into the construction of disorder-averaged response kernels. It provides a unified formulation of self-energy and Bethe-Salpeter vertex corrections for arbitrary topological charge $m\geq1$, while naturally recovering the conventional single-Weyl limit. More broadly, this framework establishes a systematic approach to investigating disorder-dressed response functions in systems where internal spinor and Landau-orbital degrees of freedom are intrinsically coupled and treated on an equal footing.\\
	\vspace{0.1mm}
	Applying this framework to tilted, disordered multi-Weyl semimetals, we uncover an orbital-resolved optical selectivity within the conventional $\Delta n=\pm1$ selection rule. We demonstrate that the allowed transition directions probe distinct orbital components in the untilted limit, while the in-plane tilt activates complementary channels without modifying the selection rule or reversing the dominance of the initially allowed channels. Furthermore, we reveal a channel-selective disorder renormalization: bulk-involving transitions acquire finite vertex corrections, whereas the self-energy-dressed
	chiral-chiral response remains unchanged upon inclusion
	of the leading-order vertex correction, irrespective of
	the presence of tilt. These findings demonstrate the importance of retaining the full pseudospin-Landau-orbital structure for resolving the microscopic optical transitions and their distinct disorder renormalization.  Beyond multi-Weyl
	semimetals, the developed operator framework provides
	a general route to investigating disorder-dressed
	response functions in Landau-quantized systems with
	higher-order momentum-dependent Hamiltonians.
\appendix
\begin{widetext}
\section{Derivation of the Green's Function in Eq.~(\ref{greens_main})}\label{Appen_A}

Here, we derive the pseudospin-Landau-orbital representation of the
Green's function given in Eq.~(\ref{greens_main}) of the main text. The derivation follows the standard spectral
decomposition of a fermion propagator in a magnetic field
\cite{
	MiranskyShovkovy2015}, generalized here to an $m$th-order 
dispersion $H_0$. % We take $\mathbf B=B\hat{\mathbf z}$ and choose the Landau gauge $\mathbf A=(-yB,0,0)$. 
The fermion propagator is defined as
\begin{equation}
\begin{aligned}
G(u,u')
={}&
i\left\langle u\left|
\left[(i\partial_t)\sigma_0-H_0\right]^{-1}
\right|u'\right\rangle
=
i\left\langle u\left|
\left[(i\partial_t)\sigma_0+H_0\right]
\left\{
\left[(i\partial_t)\sigma_0+H_0\right]
\left[(i\partial_t)\sigma_0-H_0\right]
\right\}^{-1}
\right|u'\right\rangle.
\end{aligned}
\label{eq:GF_definition}
\end{equation}
 where $u=(t,\mathbf r)$ denotes a spacetime coordinate, and
$|u\rangle\equiv |t,\mathbf r\rangle$ represents the
spacetime position eigenstate, satisfying
\begin{equation}
\langle u|\psi\rangle=\psi(t,\mathbf r),
\qquad
\langle u|u'\rangle
=\delta(t-t')\delta^{(d)}(\mathbf r-\mathbf r').
\end{equation}
In the Landau gauge ($\mathbf{A}=(-yB,0,0)$), translational invariance along the $t$, $x$ and $z$
directions allow us to Fourier transform the Green's function in
$t$, $x$ and $z$ as
\begin{align}
G(\varepsilon,k_z;y,y')
=&\int dt\,dx\,dz\,
e^{i\varepsilon(t-t')/\hbar}
e^{-ik_x(x-x')}
e^{-ik_z(z-z')}
 i\left\langle u\left|
\left[(i\partial_t)\sigma_0+H_0\right]
\left\{
\left[(i\partial_t)\sigma_0+H_0\right]
\left[(i\partial_t)\sigma_0-H_0\right]
\right\}^{-1}
\right|u'\right\rangle
\nonumber\\
=&\,i\left\langle y\left|
\left[\varepsilon\sigma_0+H_0\right]
\left\{
\left[\varepsilon\sigma_0+H_0\right]
\left[\varepsilon\sigma_0-H_0\right]
\right\}^{-1}
\right|y'\right\rangle .
\label{eq:GF_Fourier}
\end{align}
The remaining transverse dependence is expanded in the Landau-level
basis. For $n\geq m$, the bulk eigenstates are represented by the
two-component spinors
\begin{equation}
\Psi_{n,s,k_x,k_z}(y)\equiv \langle y|n,s,k_x,k_z\rangle
=
\begin{pmatrix}
p_n^s\phi_{n-m}(y-\ell_B^2k_x)
\\[3mm]
r_n^s
\phi_n(y-\ell_B^2k_x)
\end{pmatrix}.
\label{eq:LL_spinor_y}
\end{equation}
For $n<m$, the 
chiral states are
\begin{equation}
\Psi^{\mathrm{ch}}_{n,k_x}(y)\equiv \langle y|n,k_x\rangle_{\mathrm{ch}}
=
\begin{pmatrix}
0\\
\phi_n(y-\ell_B^2k_x)
\end{pmatrix}
\end{equation}
For a given Weyl node $\eta$, the coordinate-space
Green's function in Eq.~\eqref{eq:GF_Fourier} represents the matrix
element of the Green's-function operator in the
reduced transverse Hilbert space,
\begin{equation}
G_\eta(\varepsilon,k_x,k_z;y,y')
=
\langle y|\hat{G}_\eta(\varepsilon,k_x,k_z)|y'\rangle.
\end{equation}
Using the completeness relation of the bulk and
chiral Landau-level eigenstates, we resolve
$\hat{G}_\eta$ in the combined
pseudospin-Landau-orbital basis.
Suppressing the guiding-center label $k_x$ for brevity, we obtain
\begin{equation}
	\begin{aligned}
	G_\eta^\beta(\varepsilon,k_z)
	&=
	\left\{
	\begin{aligned}
	&i\sum_{n\geq m,s}
	\frac{
		|n,s\rangle\langle n,s|
		\left[\varepsilon_\beta\sigma_0+H_0\right]
		|n,s\rangle\langle n,s|
	}{
		\varepsilon_\beta^2-
		\left[E^{\mathcal B}_{\eta,n,s}(k_z)\right]^2
	}
	\\[6pt]
	&i\sum_{n<m}
	\frac{
		|n_{\rm ch}\rangle\langle n_{\rm ch}|
		\left[\varepsilon_\beta\sigma_0+H_0\right]
		|n_{\rm ch}\rangle\langle n_{\rm ch}|
	}{
		\varepsilon_\beta^2-
		\left[E^{\rm ch}_{\eta,n}(k_z)\right]^2
	}
	\end{aligned}
	\right.
	\\[6pt]
	&=
	2i\sum_{n=0}^{\infty}
	\frac{\mathcal{D}_n^\beta(\varepsilon,k_z)}
	{\varepsilon_\beta^2-\Delta_{\eta,n}^2(k_z)}.
	\end{aligned}
	\label{eq:GF_LL_resolved}
	\end{equation}
	Here, $|n,s\rangle$ and $|n_{\rm ch}\rangle$ are
	the bulk and chiral Landau-level eigenstates,
	respectively, defined in Eq.~(\ref{eq:LL_eigenstates})
	of the main text, while $\Delta_{\eta,n}(k_z)$ is
	defined in Eq.~(\ref{Delta_nkz}).
	We account for impurity-induced broadening through
	the complex energy variable
	\(
	\varepsilon_\beta
	=
	\varepsilon+i\frac{\hbar\beta}{2\tau_q},
	\)
	where $\beta=+$ ($-$) denotes the retarded (advanced)
	component and $\tau_q$ is the quantum lifetime associated
	with impurity scattering.
Also, the term appearing in the numerator is defined as
	\begin{equation}
	\left.
	\begin{aligned}
	\mathcal{D}_{n\ge m}^{\beta}{}&(\varepsilon,k_z)
	=
	\Big[
	\varepsilon_\beta
	-\hbar v_z\!\left(k_z+\eta\frac{Q}{2}\right)
	\Big]
	|\downarrow,n\rangle\langle\downarrow,n| +\tilde{\mathcal A}_m(-2)^m
	\Big[
	|\downarrow,n\rangle\langle\uparrow,n-m|
	+
	|\uparrow,n-m\rangle\langle\downarrow,n|
	\\
	&+(-1)^m
	\Big[
	\varepsilon_\beta
	+\hbar v_z\!\left(k_z+\eta\frac{Q}{2}\right)
	\Big]
	|\uparrow,n-m\rangle\langle\uparrow,n-m|
	\Big],\text{ and }
	\\
	\mathcal{D}_{n<m}^{\beta}{}&(\varepsilon,k_z)
	=
	\Big[
	\varepsilon_\beta
	-\eta \hbar v_z\!\left(k_z+\eta\frac{Q}{2}\right)
	\Big]
	|\downarrow,n\rangle\langle\downarrow,n|.
	\end{aligned}
	\right\}
	\end{equation}
To establish the correspondence between the Green's function
in the pseudospin-Landau-orbital Hilbert space given by
Eq.~\eqref{eq:GF_LL_resolved} and its conventional
coordinate-space representation, we derive the latter
in terms of Hermite and Laguerre polynomials for arbitrary
monopole charge $m$ in the following subsection.
We show that, in the limit $m=1$, this representation
recovers the previously reported Green's function for
conventional Weyl semimetals~\cite{Greens_SingleWeyl},
providing an independent consistency check of our derivation.
The explicit mapping developed below allows one to
transform between the coordinate-space and
pseudospin-Landau-orbital representations.
\subsection{Coordinate-Space Representation of Green's Function: Hermite and Laguerre Polynomials}\label{AppenA_Sub1}
Using the Green's function defined in Eq.~\eqref{eq:GF_definition}
and its Fourier-transformed form in Eq.~\eqref{eq:GF_Fourier},
we express the propagator in the transverse coordinate
representation, retaining the energy variable
$\varepsilon$, as
\begin{equation}
\begin{aligned}
G(\varepsilon,k_z;\mathbf r_\perp,\mathbf r'_\perp)
=i\left[\varepsilon\sigma_0+H_0\right]
\left\langle\mathbf r_\perp\left|
\left\{
\left[\varepsilon\sigma_0+H_0\right]
\left[\varepsilon\sigma_0-H_0\right]
\right\}^{-1}
\right|\mathbf r'_\perp\right\rangle
\end{aligned}
\label{S19}
\end{equation}
where $\mathbf r_\perp=(x,y)$.
In the Landau gauge, the normalized bulk Landau-level ($n\ge m$) eigenfunctions are
\begin{equation}
\Psi_{n,s,k_x,k_z}(\mathbf r)
=
\begin{pmatrix}
p_n^s\,
\phi_{n-m}(y-\ell_B^2k_x)
\\[3mm]
r_n^s\,
\phi_n(y-\ell_B^2k_x)
\end{pmatrix}
e^{ik_xx}e^{ik_zz}
\label{eq:LL_wavefunction}
\end{equation}
For $n<m$, the 
chiral states are
\begin{equation}
\Psi^{\mathrm{ch}}_{n,k_x,k_z}(\textbf{r})
=
\begin{pmatrix}
0\\
\phi_n(y-\ell_B^2k_x)
\end{pmatrix}e^{ik_xx}e^{ik_zz}
\end{equation}
where $
\phi_n(y-\ell_B^2k_x)
=
\frac{1}{\sqrt{2\pi \ell_B}}\,
\frac{\mathcal H_n(\xi)}
{\pi^{1/4}\sqrt{2^n n!}}\,
e^{-\xi^2/2}$ and $
\xi=\frac{y-\ell_B^2k_x}{\ell_B}$.
$\mathcal H_n(\xi)$ denotes the Hermite polynomial of order $n$. The transverse Landau orbitals satisfy the following relations

\begin{align}
\int d^2\textbf{r}_\perp\,
\Psi_{n,s,k_x,k_z}^{\dagger}(\mathbf r_\perp)
\Psi_{n',s',k_x',k_z}(\mathbf r_\perp)
&=
\delta_{nn'}\delta_{ss'}\delta(k_x-k_x')
\label{eq:LL_orthogonality}
\\
\int d^2\mathbf{r}_\perp \,
(\Psi_{n,k_x,k_z}^{{\rm ch}}(\mathbf r_\perp))^\dagger
\Psi_{n',k_x',k_z}^{\rm ch}(\mathbf r_\perp)
&=
\delta_{nn'}\,
\delta(k_x-k_x'),
\label{eq:LL_chiral_orthogonality}\\
\sum_{n\geq m,s}\int dk_x\,
\Psi_{n,s,k_x,k_z}(\mathbf r_\perp)
\Psi_{n,s,k_x,k_z}^{\dagger}(\mathbf r'_\perp)
&=
\delta^{2}(\mathbf r_\perp-\mathbf r'_\perp)\sigma_0
\label{eq:LL_completeness}
\\
\sum_{n<m}
\int dk_x\,
\Psi_{n,k_x}^{\rm ch}(\mathbf r_\perp)
\left[\Psi_{n,k_x}^{\rm ch}(\mathbf r'_\perp)\right]^\dagger
&=
\delta^{2}(\mathbf r_\perp-\mathbf r'_\perp)\frac{\sigma_0-\sigma_z}{2}
\end{align}
where $\sigma_0$ is the identity in pseudospin space.
Using the orthonormality and completeness relations,  the transverse matrix element in Eq.(\ref{S19}) is evaluated as
{\small
\begin{align}
&\left\langle \mathbf{r}_\perp\left|
\left\{
\left[\varepsilon\sigma_0+H_0\right]
\left[\varepsilon\sigma_0-H_0\right]
\right\}^{-1}
\right|\mathbf{r}'_\perp\right\rangle
\nonumber\\
&\quad =
\frac{e^{i\Phi}}{4\pi\ell_B^2}
\exp\left[
-\frac{\left(\mathbf{r}_\perp-\mathbf{r}'_\perp\right)^2}
{4\ell_B^2}
\right]
\sum_{s,s'=\pm}
\sum_{n=0}^{\infty}
\frac{
	\left[
	ss'
	\sqrt{1+\dfrac{E_{\eta,n}^{\rm ch}(k_z)}{E^\mathcal B_{\eta,n,s}(k_z)}}
	\sqrt{1+\dfrac{E_{\eta,n}^{\rm ch}(k_z)}{E^\mathcal B_{\eta,n,s'}(k_z)}}
	\mathcal L_{n-m}(z_\perp)
	+
	\sqrt{1-\dfrac{E_{\eta,n}^{\rm ch}(k_z)}{E^\mathcal B_{\eta,n,s}(k_z)}}
\sqrt{1-\dfrac{E_{\eta,n}^{\rm ch}(k_z)}{E^\mathcal B_{\eta,n,s'}(k_z)}}
\mathcal L_n(z_\perp)
	\right]
}{
	\varepsilon^2
	-{\Delta}_{\eta,n}^2(k_z)
}
\label{S26}
\end{align}
}
where $
\Phi=\frac{(y+y')(x-x')}{2\ell_B^2}$, $
z_\perp
=\frac{\left(\mathbf r_\perp-\mathbf r_\perp'\right)^2}{2\ell_B^2}
=\frac{(x-x')^2+(y-y')^2}{2\ell_B^2}$
and $\mathcal L_n(z_\perp)$ denotes the Laguerre polynomial of order $n$.
The integration over the quantum number $k_x$ is evaluated using the identity~\cite{Gradshteyn_Ryzhik}

\begin{equation}
\int_{-\infty}^{\infty} dx\,
e^{-x^2}
\mathcal H_p(x+y)\mathcal H_q(x+z)
=
2^q\sqrt{\pi}\,p!\,
z^{\,q-p}
\mathcal L_p^{\,q-p}(-2yz),
\qquad p\leq q,
\end{equation}
where $H_n(x)$ and $L_p^{q-p}(x)$ denote the
Hermite and associated Laguerre polynomials,
respectively. To make the pseudospin structure of the Landau-level expansion
explicit, it is convenient to introduce the projection operators
onto the two pseudospin sectors,
{\begin{equation}
\mathcal{P}_{\pm}
=
\frac{1}{2}
\left(
\sigma_0 \pm \sigma_z
\right).
\label{S28}
\end{equation}}
These operators obey the projector algebra
$\mathcal{P}_{\pm}^{2}=\mathcal{P}_{\pm}$,
$\mathcal{P}_{+}\mathcal{P}_{-}=0$ and
$\mathcal{P}_{+}+\mathcal{P}_{-}=\sigma_0$,
allowing the contributions from the two pseudospin sectors to be
treated separately without explicitly introducing their
eigenstates. After performing the summations over the band indices $s$ and $s'$,
the Landau-level expansion in Eq.~(\ref{S26}) can be reorganized
using the resolution of the identity Eq.(\ref{S28}) into contributions from the
two pseudospin sectors as

\begin{align}
&\left\langle \mathbf{r}_\perp\left|
\left\{
\left[\varepsilon\sigma_0+H_0\right]
\left[\varepsilon\sigma_0-H_0\right]
\right\}^{-1}
\right|\mathbf{r}'_\perp\right\rangle
=\frac{e^{i\Phi}}{4\pi\ell_B^2}
\exp\left[-\frac{\left(\mathbf r_\perp-\mathbf r_\perp'\right)^2}{4\ell_B^2}\right]
\sum_{n=0}^{\infty}
2\frac{
	\left[
	\mathcal{P}_{+}
\mathcal L_{n-m}(z_\perp)
	+
	\mathcal{P}_{-}
\mathcal L_n(z_\perp)
	\right]
}{
	\varepsilon^2-\Delta_{\eta,n}^2(k_z)
}
\end{align}
Now Eq.(\ref{S19})  can be separated into diagonal and off-diagonal
pseudospin contributions. The diagonal part gives
\begin{align}
&\Big[
\varepsilon\sigma_0
+v_z k_z\sigma_z
\Big]
\frac{e^{i\Phi}}{2\ell_B^2}
\exp\left[
-\frac{(\mathbf r_\perp-\mathbf r_\perp')^2}{4\ell_B^2}
\right]
\sum_{n=0}^{\infty}
\frac{
	2\left[
	\mathcal P_{+}\mathcal L_{n-m}(z_\perp)
	+\mathcal P_{-}\mathcal L_{n}(z_\perp)
	\right]
}{
	\varepsilon^2-
\Delta_{\eta,n}^2(k_z)
}
\nonumber\\
&=
\frac{e^{i\Phi}}{4\pi\ell_B^2}
\exp\left[
-\frac{(\mathbf r_\perp-\mathbf r_\perp')^2}{4\ell_B^2}
\right]
\sum_{n=0}^{\infty}
\frac{
2	\Big[
	\varepsilon\sigma_0
	+v_z k_z\sigma_z
	\Big]
	\left[
	\mathcal P_{+}\mathcal L_{n-m}(z_\perp)
	+\mathcal P_{-}\mathcal L_{n}(z_\perp)
	\right]
}{
	\varepsilon^2-
	\Delta_{\eta,n}^2(k_z)
}.
\label{eq:diagonal_contribution}
\end{align}
The off-diagonal term follows from
\begin{align}
&\mathcal{A}
\left(
\Pi_{+}^{m}\sigma_{-}
+\Pi_{-}^{m}\sigma_{+}
\right)
\frac{e^{i\Phi}}{2\pi\ell_B^2}
\exp\left[
-\frac{(\mathbf r_\perp-\mathbf r_\perp')^2}{4\ell_B^2}
\right]
\sum_{n=0}^{\infty}
\frac{
	2\left[
	\mathcal P_{+}\mathcal L_{n-m}(z_\perp)
	+\mathcal P_{-}\mathcal L_{n}(z_\perp)
	\right]
}{
	\varepsilon^2-
	{\Delta}^2_{\eta,n}(k_z)
}
\label{S31}
\end{align}
To evaluate the off-diagonal contribution, we express the transverse
momentum operators as differential operators,
$\Pi_x=-i\partial_x$ and $\Pi_y=-i\partial_y$, and let them act on
the Laguerre-polynomial kernel. Using the corresponding
differential identity for the Laguerre polynomials, the action of
$\Pi_\pm^m=(\Pi_x\pm i\Pi_y)^m$ generates the associated Laguerre
polynomial $\mathcal L_{n-m}^{m}(z_\perp)$ together with the complex
coordinate factors $(x-x')\pm i(y-y')$ as follows
\begin{equation}
\begin{aligned}
&\left(\Pi_x+i\Pi_y\right)^m
\sigma_- \mathcal L_n(z_\perp)
+
\left(\Pi_x-i\Pi_y\right)^m
\sigma_+ \mathcal L_n(z_\perp)
\\
&=
\left(\frac{i}{\ell_B^2}\right)^m
\mathcal L_{n-m}^{m}(z_\perp)
\Big\{
\big[(x-x')+i(y-y')\big]^m\sigma_-
+
\big[(x-x')-i(y-y')\big]^m\sigma_+
\Big\}
\end{aligned}
\end{equation}The resulting coordinate factors can be expressed in terms of the
relative in-plane separation. Introducing polar coordinates,
$x-x'=r_\perp\cos\theta$ and $y-y'=r_\perp\sin\theta$, we obtain
$(x-x')\pm i(y-y')=r_\perp e^{\pm i\theta}$, which gives
\begin{equation}
\begin{aligned}
&\big[(x-x')+i(y-y')\big]^m\sigma_-
+\big[(x-x')-i(y-y')\big]^m\sigma_+
=
r_\perp^m
\left(
e^{im\theta}\sigma_-
+e^{-im\theta}\sigma_+
\right)
\end{aligned}
\end{equation}Consequently, the off-diagonal contribution in Eq.(\ref{S31}) becomes
\begin{align}
&\frac{e^{i\Phi}}{2\pi\ell_B^2}
\exp\left[
-\frac{(\mathbf r_\perp-\mathbf r_\perp')^2}{4\ell_B^2}
\right]
\sum_{n=0}^{\infty}
\frac{
	\left(\dfrac{i}{\ell_B^2}\right)^m
	r_\perp^m
	\left(
	e^{im\theta}\sigma_{-}
	+e^{-im\theta}\sigma_{+}
	\right)
\mathcal L_{n-m}^{m}(z_\perp)
}{
	\varepsilon^2-
		{\Delta}^2_{\eta,n}(k_z)
}
\label{eq:offdiagonal_contribution}
\end{align}
We obtain the full propagator in the 
coordinate-space representation as
	\begin{equation}
	\begin{aligned}
	G(\varepsilon,k_z;\mathbf r_\perp,\mathbf r'_\perp)
	={}&e^{i\Phi(\mathbf r_\perp,\mathbf r'_\perp)}
	\overline{G}
	(\varepsilon,k_z;\mathbf r_\perp-\mathbf r'_\perp)
	\end{aligned}
	\label{eq:full_propagator}
	\end{equation}
where $\Phi(\mathbf r_\perp,\mathbf r'_\perp)$ denotes the 
Schwinger phase, while $\overline{G}$ depends only on the 
relative transverse coordinate.
Combining Eqs.~\eqref{eq:diagonal_contribution} and
\eqref{eq:offdiagonal_contribution}, the Green's function can therefore
be expressed as
\begin{align}
&\overline{G}_\eta(\varepsilon,k_z;\mathbf r_\perp-\mathbf r_\perp')
=
i\frac{e^{i\Phi}}{4\pi \ell_B^2}
\exp\left[
-\frac{(\mathbf r_\perp-\mathbf r_\perp')^2}{4\ell_B^2}
\right]
\sum_{n=0}^{\infty}
\frac{1}{
	\varepsilon^2-
		{\Delta}^2_{\eta,n}(k_z)
}
\nonumber\\
&\quad\times
\Bigg\{
2\Big[
\varepsilon\sigma_0
+v_z k_z\sigma_z
\Big]
\Big[
\mathcal P_{+}\mathcal L_{n-m}(z_\perp)
+\mathcal P_{-}\mathcal L_{n}(z_\perp)
\Big]
+\left(\frac{i}{\ell_B^2}\right)^m
r_\perp^m
\left(
e^{im\theta}\sigma_{-}
+e^{-im\theta}\sigma_{+}
\right)
\mathcal L_{n-m}^{m}(z_\perp)
\Bigg\}
\label{eq:green_function_operator}
\end{align}
We next Fourier transform the propagator with respect to the transverse
coordinates,
where $\mathbf{k}=(\mathbf{k}_\perp,k_z)$ and
$\mathbf{k}_\perp=(k_x,k_y)$. For convenience, we
denote the relative in-plane coordinate by
$\mathbf{r}_\perp-\mathbf{r}'_\perp\equiv\mathbf{r}_\perp$.
In cylindrical coordinates, we write
$\mathbf{k}_\perp=k_\perp(\cos\varphi,\sin\varphi)$
and $\mathbf{r}_\perp=r_\perp(\cos\theta,\sin\theta)$,
where $k_\perp=|\mathbf{k}_\perp|$ and
$r_\perp=|\mathbf{r}_\perp|$.
Using
$\mathbf{k}_\perp\cdot\mathbf{r}_\perp
=k_\perp r_\perp\cos(\theta-\varphi)$,
the angular integral evaluates to
\begin{equation}
\int_{0}^{2\pi}d\theta\,
e^{-ik_\perp r_\perp\cos(\theta-\varphi)}
=
2\pi J_0(k_\perp r_\perp).
\end{equation}where $J_\nu(x)$ denotes the Bessel function.
The remaining radial integral is evaluated using the identity~\cite{Gradshteyn_Ryzhik}
\begin{equation}
\int_{0}^{\infty}dx\,
x^{\nu+1}e^{-\beta x^2}
\mathcal L_n^{\nu}(\alpha x^2)J_\nu(xy)
=
\frac{y^\nu}{(2\beta)^{\nu+1}}
\left(\frac{\beta-\alpha}{\beta}\right)^n
e^{-y^2/(4\beta)}
\mathcal L_n^\nu
\left[
\frac{\alpha y^2}{4\beta(\alpha-\beta)}
\right]
\end{equation}
For the diagonal contribution, we apply the Laguerre-Bessel
integral identity with $\nu=0$, $\beta=1/(4\ell_B^2)$,
$\alpha=1/(2\ell_B^2)$, $x=r_\perp$ and $y=k_\perp$.
Consequently,
\begin{equation}
\int_{0}^{\infty}dr_\perp\,r_\perp\,
e^{-r_\perp^2/(4\ell_B^2)}
\mathcal L_n\left(\frac{r_\perp^2}{2\ell_B^2}\right)
J_0(k_\perp r_\perp)
=
2\ell_B^2(-1)^n
e^{-k_\perp^2\ell_B^2}
\mathcal L_n(2k_\perp^2\ell_B^2)
\end{equation}
The corresponding result for the $\mathcal L_{n-m}$ term is
\begin{equation}
\int_{0}^{\infty}dr_\perp\,r_\perp\,
e^{-r_\perp^2/(4\ell_B^2)}
\mathcal L_{n-m}\left(\frac{r_\perp^2}{2\ell_B^2}\right)
J_0(k_\perp r_\perp)
=
2\ell_B^2(-1)^{n-m}
e^{-k_\perp^2\ell_B^2}
\mathcal L_{n-m}(2k_\perp^2\ell_B^2)
\end{equation}
Thus, the diagonal part of the Fourier-transformed propagator becomes
\begin{align}
i\,e^{-k_\perp^2\ell_B^2}
\sum_{n=0}^{\infty}
\frac{2(-1)^n
	\left[
	\varepsilon\sigma_0
	+v_zk_z\sigma_z
		\right]}
{\varepsilon^2-
		{\Delta}^2_{\eta,n}(k_z)}
\left[
\mathcal{P}_{-}
\mathcal L_n\!\left(2k_\perp^2\ell_B^2\right)
+
(-1)^m\mathcal{P}_{+}
\mathcal L_{n-m}\!\left(2k_\perp^2\ell_B^2\right)
\right]
\label{S41}
\end{align}
For the off-diagonal contribution, we have
\begin{equation}
\mathcal{A}\frac{1}{4\pi}{\left(\frac{i}{\ell_B^2}\right)}^{m+1}
\int
 d\textbf{r}_\perp d\varphi\,\textbf{r}_\perp e^{-\frac{\mathbf r_\perp^2}{4\ell_B^2}}
e^{-i\mathbf k_\perp\cdot\mathbf r_\perp}
\left[
r_\perp^m
\left(
e^{im\varphi}\sigma_-
+
e^{-im\varphi}\sigma_+
\right)
\right]
\frac{\mathcal L_{n-m}^{m}(z_\perp)}
{\varepsilon^2-	{\Delta}^2_{\eta,n}(k_z)}
\label{S42}
\end{equation}
To evaluate the off-diagonal contribution, we first perform the angular
integration. Writing
$
\mathbf{k}_\perp\cdot\mathbf{r}_\perp
=
k_\perp r_\perp\cos(\varphi-\theta)$
the angular integrals are given by
\begin{equation}
\int_{0}^{2\pi}d\varphi\,
e^{-ik_\perp r_\perp\cos(\varphi-\theta)}
e^{\pm im\varphi}
=
2\pi(-i)^m e^{\pm im\theta}
J_m(k_\perp r_\perp).
\end{equation}
Using these results, the off-diagonal contribution in Eq.(\ref{S42}) becomes
\begin{align}
2\pi\mathcal{A}\frac{1}{4\pi}{\left(\frac{i}{\ell_B^2}\right)}^{m+1}
(-i)^m
\sum_{n=0}^{\infty}
\frac{
	e^{im\theta}\sigma_-
	+
	e^{-im\theta}\sigma_+
}
{\varepsilon^2-
		{\Delta}^2_{\eta,n}(k_z)}
\int_{0}^{\infty}d\textbf{r}_\perp\,
\textbf{r}_\perp^{m+1}
e^{-\textbf{r}_\perp^2/4\ell_B^2}
\mathcal L_{n-m}^{m}
\left(
\frac{r_\perp^2}{2\ell_B^2}
\right)
J_m(k_\perp r_\perp)
\label{S44}
\end{align}
 Using the standard integral involving the associated
 Laguerre and Bessel functions~\cite{Gradshteyn_Ryzhik},
 the radial integral in Eq.~\eqref{S44} evaluates to

\begin{align}
&\int_{0}^{\infty}dr_\perp\,
r_\perp^{m+1}
e^{-r_\perp^2/(4\ell_B^2)}
\mathcal L_{n-m}^{m}
\left(
\frac{r_\perp^2}{2\ell_B^2}
\right)
J_m(k_\perp r_\perp)
=
k_\perp^m
(2\ell_B^2)^{m+1}
(-1)^{n-m}
e^{-k_\perp^2\ell_B^2}
\mathcal L_{n-m}^{m}
\left(
2k_\perp^2\ell_B^2
\right)
\end{align}

Now, the off-diagonal contribution simplifies to
\begin{align}
i \,e^{-k_\perp^2\ell_B^2}(-2)^m \mathcal{A} 
	\sum_{n=0}^{\infty}(-1)^{n}
	\frac{
		k_\perp^m(e^{im\theta}\sigma_-
		+
		e^{-im\theta}\sigma_+)
	}
	{\varepsilon^2-
		{\Delta}^2_{\eta,n}(k_z)}
\mathcal L_{n-m}^{m}
\left(
2k_\perp^2\ell_B^2
\right)
\label{S47}
\end{align}
Combining the diagonal and off-diagonal contributions
from Eqs.~\eqref{S41} and \eqref{S47}, respectively,
and incorporating impurity-induced broadening through
the replacement $\varepsilon\rightarrow\varepsilon_\beta$,
we obtain the disorder-dressed Green's function in
momentum space as
\begin{equation}
\begin{aligned}
\overline{G}_\eta^\beta(\varepsilon,\mathbf{k})
={}&i\,e^{-k_\perp^2\ell_B^2}
\sum_{n=0}^{\infty}(-1)^n
\frac{\mathcal{D}^\beta_n(\varepsilon_\beta,k_z)}
{\varepsilon_\beta^2-\Delta_{\eta,n}^2(k_z)}.
\end{aligned}
\label{S49}
\end{equation}
where 
\begin{equation}
\begin{aligned}
\mathcal{D}^\beta_{n\geq m}(\varepsilon,k_z)=
 2\left[ \varepsilon_\beta\sigma_0 +v_zk_z\sigma_z \right][ \mathcal{P}_- \mathcal L_n\!\left(2k_\perp^2\ell_B^2\right)-\mathcal{P}_+ \mathcal L_{n-m}\!\left(2k_\perp^2\ell_B^2\right)]+\mathcal{A}{(-2)^m k_\perp^m
 	\left(
 	e^{im\theta}\sigma_-
 	+
 	e^{-im\theta}\sigma_+
 	\right)\mathcal L_{n-m}^{m}\!\left(2k_\perp^2\ell_B^2\right)}
 \label{S50}
\end{aligned}
	\end{equation}
	and
	\begin{equation}
	\begin{aligned}
	&\mathcal{D}^\beta_{n<m}(\varepsilon,k_z)
	=
	\Big[
	\varepsilon_\beta
	-\hbar v_z\!\left(k_z+\eta\frac{Q}{2}\right)
	\Big]\mathcal{P}_- \mathcal L_n\!\left(2k_\perp^2\ell_B^2\right)
	\label{S51}
	\end{aligned}
	\end{equation}

We thus establish the correspondence between the Laguerre-polynomial representation in Eq.(\ref{S49}) and Pseudospin-Landau level spinor representations in Eq.(\ref{eq:GF_LL_resolved}) through the following representation mappings :
\begin{align}
(-1)^n e^{-k_\perp^2\ell_B^2}
\mathcal L_n\!\left(2k_\perp^2\ell_B^2\right)
&\longrightarrow
|\downarrow,n\rangle\langle\downarrow, n|
\\
(-1)^n e^{-k_\perp^2\ell_B^2}
\mathcal L_{n-m}\!\left(2k_\perp^2\ell_B^2\right)
&\longrightarrow
|\uparrow,n-m\rangle\langle\uparrow, n-m|\\
(-1)^n k_\perp^m e^{im\theta}
e^{-k_\perp^2\ell_B^2}
\mathcal L_{n-m}^{m}\!\left(2k_\perp^2\ell_B^2\right)
&\longrightarrow
\left(\frac{\sqrt{2}}{\ell_B}\right)^m
|\downarrow,n\rangle\langle\uparrow, n-m|
\\
(-1)^n k_\perp^m e^{-im\theta}
e^{-k_\perp^2\ell_B^2}
\mathcal L_{n-m}^{m}\!\left(2k_\perp^2\ell_B^2\right)
&\longrightarrow
\left(\frac{\sqrt{2}}{\ell_B}\right)^m
|\uparrow,n-m\rangle\langle\downarrow, n|
\end{align}
This correspondence provides a consistency check of the new formalism formulated in the pseudospin-Landau-level basis by demonstrating its equivalence to the conventional Laguerre-polynomial representation.

\subsection{Consistency Check of the Green's Function in Eq.(\ref{S49}):	Recovery of the Known Single-Weyl Result}\label{AppenA_Sub2}

\label{sec:SM_single_weyl_check}
To verify the general-$m$ Green's function in the
Laguerre-polynomial representation, we consider
its single-Weyl limit ($m=1$) and compare it
with the previously reported result
in Ref. \cite{Greens_SingleWeyl} .
The momentum-space Green's function that we have derived
in Eq.~\eqref{S49} reads
\begin{equation}
\overline{G}^\beta_\eta(\varepsilon,\mathbf{k})
=
i e^{-k_\perp^2\ell_B^2}
\sum_{n=0}^{\infty}(-1)^n
\frac{\mathcal D_n^\beta(\varepsilon,k_z)}
{\varepsilon_\beta^2-
	\Delta_{\eta,n}^2(k_z)}
\label{eq:SM_GF_check_general}
\end{equation}
For the bulk Landau levels ($n\geq m$),
the numerator is
	\begin{equation}
	\begin{aligned}
	\mathcal D_{n\geq m}^\beta(\varepsilon,\mathbf{k})
	=
	2\left[
	\varepsilon_\beta\sigma_0
	+v_zk_z\sigma_z
	\right]
	\left[
	\mathcal P_-\mathcal L_n(2k_\perp^2\ell_B^2)
	-\mathcal P_+\mathcal L_{n-m}(2k_\perp^2\ell_B^2)
	\right]+
	\mathcal A(-2)^m k_\perp^m
	\left(
	e^{im\theta}\sigma_-
	+e^{-im\theta}\sigma_+
	\right)
\mathcal L_{n-m}^{m}(2k_\perp^2\ell_B^2)
	\end{aligned}
	\label{eq:SM_GF_check_bulk}
	\end{equation}
Setting $m=1$, the bulk sector begins at
$n=1$, while the chiral sector contains
only the $n=0$ Landau level. The bulk
numerator consequently reduces to
	\begin{equation}
	\begin{aligned}
\mathcal D_{n\geq m}^\beta
	\left(\varepsilon,\mathbf{k}\right)|_{m=1}
	={}&
	2\left[
	\varepsilon_\beta\sigma_0
	+v_zk_z\sigma_z
	\right]
	\left[
	\mathcal P_-\mathcal L_n(2k_\perp^2\ell_B^2)
	-\mathcal P_+\mathcal L_{n-1}(2k_\perp^2\ell_B^2)\right]-4\hbar v\,\boldsymbol{\sigma}\cdot\mathbf{k}_{\perp}
	\mathcal L_{n-1}^{1}\left(2k_{\perp}^{2}\ell_{B}^{2}\right)
		\end{aligned}
	\label{eq:SM_GF_check_m1_bulk}
	\end{equation}
The corresponding bulk Landau-level($ n\geq1$) dispersion for $m=1$ is
\begin{equation}
\Delta_{\eta,n}(k_z)
=
\sqrt{\left[\hbar v_z \left(k_z+\eta\frac{Q}{2}\right)\right]^2
	+\frac{2\mathcal A^2 n}{\ell_B^2}}
\label{eq:SM_GF_check_m1_dispersion}
\end{equation}
The bulk Green's function obtained in the $m=1$ limit
exactly reproduces Eqs.~(5) and (6)in Ref. \cite{Greens_SingleWeyl} . This agreement provides
an independent consistency check of the
Green's function for arbitrary $m$ in \eqref{S49}.

	%===========================================================
	\section{Operator Formulation for Disorder-Averaged Magneto-Optical Hall Response in Untilted Multi-Weyl Semimetals}\label{AppenB}
	%===========================================================	
\begin{figure}[b]
	\centering
	\includegraphics[width=75.5mm,height=80.5mm]{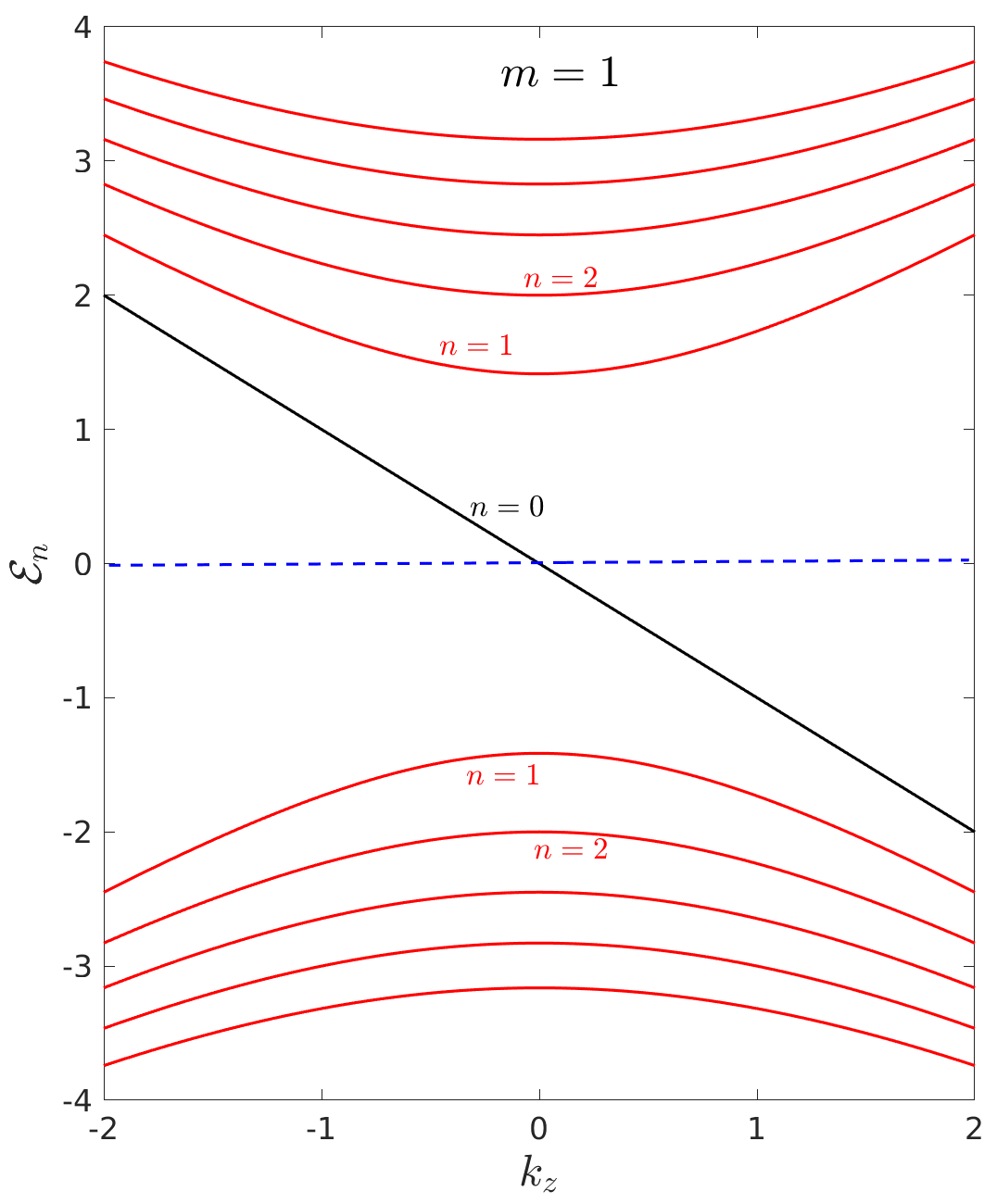}
	\caption{\label{fig:LL_m1_untilted}
		Landau-level dispersion of an untilted single-Weyl
		semimetal ($m=1$) as a function of $k_z$.
		Red curves denote the positive- and negative-energy
		bulk branches ($n\geq1$), while the black line
		represents the chiral $n=0$ Landau level.
		The blue dashed line marks the chemical potential
		$\mu=0$.
		The bulk branches are symmetric about $k_z=0$,
		whereas the chiral mode disperses linearly.
		For $m=1$, only one chiral Landau level exists,
		so the chiral-chiral (CC) transition channel
		is absent, optical transitions involve bulk-bulk
		(BB) or bulk-chiral (BC) states.
	}
\end{figure}
Having established the Green's function of the untilted
multi-Weyl semimetal in Eq.~\eqref{eq:GF_LL_resolved}, we now
proceed to calculate the magneto-optical Hall conductivity
defined in Eq.~\eqref{Optical_conductivity} within the
same pseudospin-Landau-orbital basis. This requires
the explicit evaluation of the bare current-current
correlation kernel defined in Eq.~\eqref{eq:kernel_m1},
incorporating the self-energy
corrections, and the transverse velocity vertices
$v_x$ and $v_y$ given in Eqs.~\eqref{eq:vx_operator}
and \eqref{eq:vy_operator}, respectively.

As formulated in Eq.~\eqref{eq:projected_kernel},
the bare kernel is projected onto the relevant
pseudospin-Landau-orbital states rather than reducing
the correlation kernel to a pseudospin trace.
This projection is particularly important for $m>1$,
where the velocity vertices explicitly contain
Landau-level ladder operators that couple the
pseudospin and orbital degrees of freedom.
The action of these ladder operators on the
corresponding Landau-orbital states is given by
\begin{equation}
\begin{aligned}
a^{m-1}\ket{\phi_n}
&=
\sqrt{\frac{n!}{(n-m+1)!}}
\ket{\phi_{n-m+1}},\\
(a^\dagger)^{m-1}\ket{\phi_{n-m}}
&=
\sqrt{\frac{(n-1)!}{(n-m)!}}
\ket{\phi_{n-1}}.
\end{aligned}
\label{eq:ladder_operator_action}
\end{equation}
These relations establish the orbital-index changes
associated with the pseudospin transitions in the
bare velocity vertices.

Using these identities, together with the velocity
vertices in Eqs.~\eqref{eq:vx_operator} and
\eqref{eq:vy_operator} and the Landau-level
representation of the Green's function in
Eq.~\eqref{greens_main}, we explicitly evaluate the
two projected matrix elements in
Eq.~\eqref{eq:projected_kernel}.
Their structure depends on whether the participating
Landau levels belong to the bulk or chiral sectors.
The Landau-level spectrum of the untilted single-Weyl
system ($m=1$) is illustrated in
Fig.~[\ref{fig:LL_m1_untilted}].
We therefore decompose the resulting kernel into
three distinct transition channels as
\begin{equation}
\sum_n K_n^{(0)}(\varepsilon,\varepsilon')
=
\sum_n\left(
K_n^{\rm BB(0)}(\varepsilon,\varepsilon')
+
K_n^{\rm BC(0)}(\varepsilon,\varepsilon')
+
K_n^{\rm CC(0)}(\varepsilon,\varepsilon')
\right),
\end{equation}
corresponding to bulk-bulk (BB), bulk-chiral (BC),
and chiral-chiral (CC) transitions. The BB contribution can be further resolved into the
two pseudospin-Landau-orbital components
\begin{equation}
\sum_{n}K_n^{\rm BB(0)}
=\sum_{n}\left(
K_{n,\phi_n}^{\rm BB(0)}
+
K_{n,\phi_{n-m}}^{\rm BB(0)}\right)
\label{eq:orbital_resoved_LL}
\end{equation}
where $\phi_n$ and $\phi_{n-m}$ denote the
$|\downarrow,n\rangle$ and $|\uparrow,n-m\rangle$
orbital components, respectively. This decomposition
allows the corresponding optical Hall conductivity
to be resolved as
\begin{equation}
\sigma_{xy}^{\rm BB}(\omega)
=
\sigma_{xy}^{\phi_n}(\omega)
+
\sigma_{xy}^{\phi_{n-m}}(\omega)
\end{equation}
In the untilted limit, the two orbital projections
selectively contribute to the $\Delta n=+1$ and
$\Delta n=-1$ transitions, respectively.
While the conventional Laguerre-polynomial formulation
recovers these selection rules, the present operator
approach in pseudospin-Landau Level basis explicitly identifies the Landau-orbital
component responsible for each transition.
\subsection{Bulk-bulk contribution}\label{AppenB_Sub1}
%-----------------------------------------------------------
For $n,n'\geq m$, both pseudospin-Landau orbital
components are present. Here, $n$ and $n'$ denote
the initial and final Landau-level indices associated
with $G^\gamma_\eta$ and $G^\beta_\eta$, respectively, with
$\Delta n=n'-n$. 
The BB kernel therefore contains two diagonal
orbital projections

\begin{equation}
	\begin{aligned}
K_n^{\rm BB(0)}(\varepsilon,\varepsilon')
\propto
\langle\uparrow,n-m|
v_xG^\beta_\eta(\varepsilon,k_z)  v_yG^\gamma_\eta(\varepsilon',k_z)
|\uparrow,n-m\rangle
+\langle\downarrow,n|
v_xG^\beta_\eta(\varepsilon,k_z) v_yG^\gamma_\eta
(\varepsilon',k_z) |\downarrow,n\rangle
	\end{aligned}
\end{equation}
We denote the contributions from the
$|\downarrow,n\rangle$ and $|\uparrow,n-m\rangle$
orbital projections by $K_{n,\phi_n}^{\rm BB(0)}$
and $K_{n,\phi_{n-m}}^{\rm BB(0)}$ respectively.
Accordingly, the BB kernel decomposes as
\begin{equation}
\sum_{n}K_n^{\rm BB(0)}
=\sum_{n}\left(
K_{n,\phi_n}^{\rm BB(0)}
+
K_{n,\phi_{n-m}}^{\rm BB(0)}\right)
\end{equation}
where the two orbital-resolved contributions are defined as
\begin{equation}
\begin{aligned}
K_{n,\phi_n}^{\rm BB(0)}
&\propto
\left\langle \downarrow,n\left|
v_x\mathcal{G}_\eta^{\beta}(\varepsilon,k_z)
v_y\mathcal{G}_\eta^{\gamma}(\varepsilon',k_z)
\right|\downarrow,n\right\rangle
\\
K_{n,\phi_{n-m}}^{\rm BB(0)}
&\propto
\left\langle \uparrow,n-m\left|
v_x\mathcal{G}_\eta^{\beta}(\varepsilon,k_z)
v_y\mathcal{G}_\eta^{\gamma}(\varepsilon',k_z)
\right|\uparrow,n-m\right\rangle
\end{aligned}
\end{equation}
 For the $\Delta n=1\, (n'= n+1)$ channel, the two orbital-resolved matrix elements are
\begin{equation}
\begin{aligned}
&\left\langle \uparrow,n-m\left|
v_xG^\beta_\eta(\varepsilon,k_z)  v_yG^\gamma_\eta(\varepsilon',k_z) 
\right|\uparrow,n-m\right\rangle
=0
\end{aligned}
\label{eq:SM_BB_up}
\end{equation}
\begin{equation}
\begin{aligned}
\left\langle \downarrow,n\left|
v_xG^\beta_\eta(\varepsilon,k_z)  v_yG^\gamma_\eta(\varepsilon',k_z) 
\right|\downarrow,n\right\rangle
&=
-4i(-1)^m\nu_m^2\frac{n!}{(n+1-m)!}
\frac{
\varepsilon_\beta+v_z\left(k_z+\eta\frac{Q}{2}\right)
}{\varepsilon_\beta^2-{\Delta_{\eta,n'}(k_z)}^2}
\frac
{\varepsilon_\gamma-v_z\left(k_z+\eta\frac{Q}{2}\right)}{\varepsilon_\gamma^2-{\Delta_{\eta,n}(k_z)}^2}
\end{aligned}
\label{S63}
\end{equation}
where the complex frequencies are defined as $
\varepsilon_\beta=\varepsilon+\frac{i\hbar\beta}{2\tau_q}$ and  $
\varepsilon_\gamma=\varepsilon'+\frac{i\hbar\gamma}{2\tau_q}.$
For the $\Delta n=-1\, (n'= n-1) $ channel, the relevant orbital-resolved matrix elements are
\begin{equation}
\begin{aligned}
\left\langle \uparrow,n-m\left|
v_xG^\beta_\eta(\varepsilon,k_z)  v_yG^\gamma_\eta(\varepsilon',k_z) 
\right|\uparrow,n-m\right\rangle
=&4i(-1)^m\nu_m^2
\frac{(n-1)!}{(n-m)!}\frac{
\varepsilon_\beta-v_z\left(k_z+\eta\frac{Q}{2}\right)}{\varepsilon_\beta^2-{\Delta_{\eta,n'}(k_z)}^2}
\frac{\varepsilon_\gamma+v_z\left(k_z+\eta\frac{Q}{2}\right)}{\varepsilon_\gamma^2-{\Delta_{\eta,n}(k_z)}^2}
\end{aligned}
\label{eq:SM_BB_up_Deltan_minus}
\end{equation}
\begin{equation}
\begin{aligned}
&\left\langle \downarrow,n\left|
v_xG^\beta_\eta(\varepsilon,k_z)  v_yG^\gamma_\eta(\varepsilon',k_z) 
\right|\downarrow,n\right\rangle
=0
\end{aligned}
\label{eq:SM_BB_down_Deltan_minus}
\end{equation}
Thus the two
projections reduce to the orbital-selective $\Delta n=\pm1$ channels:
\begin{equation}
\begin{aligned}
\Delta n=+1:\quad&
\langle\uparrow,n-m|
v_xG^\beta_\eta(\varepsilon,k_z)  v_yG^\gamma_\eta(\varepsilon',k_z) 
|\uparrow,n-m\rangle=0,
&
\langle\downarrow,n|
v_xG^\beta_\eta(\varepsilon,k_z)  v_yG^\gamma_\eta(\varepsilon',k_z) 
|\downarrow,n\rangle\neq0
\\
\Delta n=-1:\quad&
\langle\uparrow,n-m|
v_xG^\beta_\eta(\varepsilon,k_z)  v_yG^\gamma_\eta(\varepsilon',k_z) 
|\uparrow,n-m\rangle\neq0,
&
\langle\downarrow,n|
v_xG^\beta_\eta(\varepsilon,k_z)  v_yG^\gamma_\eta(\varepsilon',k_z) 
|\downarrow,n\rangle=0
\end{aligned}
\label{eq:SM_orbital_selectivity}
\end{equation}

%-----------------------------------------------------------
\subsection{Bulk-chiral contribution}\label{AppenB_Sub2}
%-----------------------------------------------------------

A bulk-chiral transition connects a two-component bulk Landau level to a single-component chiral Landau level. Since the chiral state contains only the $|\downarrow,n\rangle$ component, the corresponding bulk-chiral kernel involves only the $(\downarrow)$-sector matrix element, given by
\begin{equation}
K_n^{\rm BC(0)}(\varepsilon,\varepsilon')
\propto
\left\langle \downarrow,n\left|
v_xG^\beta_\eta(\varepsilon,k_z)
v_yG^\gamma_\eta(\varepsilon',k_z)
\right|\downarrow,n\right\rangle
\label{eq:SM_BC_trace}
\end{equation}
Here, $n$ and $n'$ denote the Landau-level indices with $n'\geq m$ and $n<m$. The corresponding orbital-projected matrix element is
\begin{equation}
\begin{aligned}
\left\langle \downarrow,n\left|
v_xG^\beta_\eta(\varepsilon,k_z) v_yG^\gamma_\eta(\varepsilon',k_z)
\right|\downarrow,n\right\rangle=&
-4i\,(-1)^m\nu_m^2\frac{n!}{(n+1-m)!}
\frac{
\varepsilon_\beta-v_z \left(k_z+\eta\frac{Q}{2}\right)
}{\varepsilon_\beta^2-{\Delta_{\eta,n'}(k_z)}^2}
\frac{
\varepsilon_\gamma+v_z\left(k_z+\eta\frac{Q}{2}\right)
}{\varepsilon_\gamma^2-{\Delta_{\eta,n}(k_z)}^2}
\end{aligned}
\label{eq:SM_BC_Deltan_plus}
\end{equation}

	%-----------------------------------------------------------
	\subsection{Chiral-chiral contribution}\label{AppenB_Sub3}
	%-----------------------------------------------------------
	
		%==========================================================
		The chiral Landau-level ($n<m$) dispersion $
	{E^{\rm{ch}}_{\eta,n}(k_z)}
		=
		-\hbar\eta v_z\left(k_z+\eta\frac{Q}{2}\right)$
		is independent of the Landau-level index $n$. Consequently, all chiral Landau levels are degenerate at a given $k_z$, precluding finite-frequency optical transitions between them. This motivates us to investigate tilted multi-Weyl semimetals by incorporating a tilt term into the Hamiltonian. In particular, the tilt lifts the degeneracy among the chiral Landau levels, thereby enabling chiral-chiral optical transitions. Its contribution to the optical Hall conductivity is examined in the following section.
\section{Bethe-Salpeter Vertex Corrections in the Operator Representation}\label{AppenC}
%===========================================================
While the self-energy corrections account for
disorder-induced quasiparticle broadening, impurity
scattering also renormalizes the current vertex.
The corresponding disorder-dressed current vertex
$\Gamma_y^{\beta\gamma}$ is defined in
Eq.~\eqref{eq:gamma_definition}. For short-range
scalar disorder, we now explicitly evaluate the
leading-order vertex correction within the
pseudospin-Landau-orbital representation. The first-order ladder contribution to the disorder-dressed current vertex is given by
\vspace{-2mm}
	
\begin{equation}
	\delta\Gamma_y^{\beta\gamma}(\varepsilon,\varepsilon')
	=
	\mathcal J
	\int\frac{dq_z}{2\pi\ell_B^2}
		\mathcal M_{n'n}^{\beta\gamma}(q_z,\varepsilon,\varepsilon')
	\label{eq:SM_deltaGamma}
	\end{equation}

	We evaluate the operator product
	$G^\beta_\eta v_yG^\gamma_\eta$ in the
	pseudospin-Landau-orbital basis and denote
	its matrix elements between the $n$th and
	$n'$th Landau-level sectors by
	$\mathcal M_{n'n}^{\beta\gamma}$.
	The Landau-level sums and orbital overlaps
	are subsequently evaluated according to
	the disorder contraction.
		To evaluate this contribution in the pseudospin-Landau level representation, we project the operator product \(G^\beta_\eta v_yG^\gamma_\eta\) onto the pseudospin-Landau-orbital basis. Accordingly its matrix representation, connecting the Landau levels \(n\) and \(n'\), is expressed as
\begin{equation}
	\mathcal M_{n'n}^{\beta\gamma}(q_z,\varepsilon,\varepsilon')
	=
	\begin{pmatrix}
	\langle \uparrow,\phi_{n'-m}|
	G^\beta_\eta(\varepsilon,q_z) v_yG^\gamma_\eta(\varepsilon',q_z)
	|\uparrow,\phi_{n-m}\rangle
	&
	\langle \uparrow,\phi_{n'-m}|
	G^\beta_\eta(\varepsilon,q_z) v_yG^\gamma_\eta(\varepsilon',q_z)
	|\downarrow,\phi_n\rangle
	\\[2mm]
	\langle \downarrow,\phi_{n'}|
	G^\beta_\eta(\varepsilon,q_z) v_yG^\gamma_\eta(\varepsilon',q_z)
	|\uparrow,\phi_{n-m}\rangle
	&
	\langle \downarrow,\phi_{n'}|
	G^\beta_\eta(\varepsilon,q_z) v_yG^\gamma_\eta(\varepsilon',q_z)
	|\downarrow,\phi_n\rangle
	\end{pmatrix}
	\label{eq:SM_M_matrix}
	\end{equation}
To identify the matrix elements contributing to the
projected vertex correction, we define the operator
\begin{equation}
\mathcal O^{\beta\gamma}
=
G^\beta_\eta(\varepsilon,q_z)\,
v_y\,
G^\gamma_\eta(\varepsilon',q_z)
\end{equation}
The bare current vertex couples the pseudospin
transitions $\downarrow\rightarrow\uparrow$ and
$\uparrow\rightarrow\downarrow$ to the ladder operators
$a^{m-1}$ and $(a^\dagger)^{m-1}$, respectively.
We therefore examine the action of
$\mathcal O^{\beta\gamma}$ on the two pseudospin-Landau-orbital
basis states separately.

Acting with $\mathcal O^{\beta\gamma}$ on the
basis state $\ket{\uparrow,\phi_{n-m}}$ generates
a down-pseudospin component of the form
\begin{equation}
\mathcal O^{\beta\gamma}
\ket{\uparrow,\phi_{n-m}}
\longrightarrow
\ket{\downarrow,\phi_{n'}}.
\end{equation}
Among the resulting terms proportional to
$\delta_{n',n+1}$ and $\delta_{n',n-1}$,
only the term with $\delta_{n',n-1}$ is allowed
within the adopted projection, as it yields the
orbital-index change associated with the raising
operator $(a^\dagger)^{m-1}$, namely,
\begin{equation}
\Delta N
=n'-(n-m)
=(n-1)-(n-m)
=m-1.
\end{equation}

Similarly, acting with $\mathcal O^{\beta\gamma}$
on $\ket{\downarrow,\phi_n}$ generates an
up-pseudospin component of the form
\begin{equation}
\mathcal O^{\beta\gamma}
\ket{\downarrow,\phi_n}
\longrightarrow
\ket{\uparrow,\phi_{n'-m}}.
\end{equation}
Here, the term proportional to $\delta_{n',n+1}$
reproduces the orbital-index change associated
with $a^{m-1}$, yielding
\begin{equation}
\Delta N
=(n'-m)-n
=(n+1-m)-n
=-(m-1).
\end{equation}
Here, $\Delta N$ denotes the difference
between the final and initial harmonic-oscillator
indices. Accordingly, the projected vertex correction
retains the matrix elements satisfying
\begin{equation}
\Delta N=
\begin{cases}
-(m-1), & \downarrow\text{ to }\uparrow,\\
+(m-1), & \uparrow\text{ to }\downarrow.
\end{cases}
\end{equation}
In the single-Weyl limit ($m=1$), this projection
reduces to orbital-index conservation while allowing
pseudospin transitions, consistent with the conventional vertex formulation
in the single-Weyl limit, where the matrix product
$G^\beta_\eta v_y G^\gamma_\eta$ is evaluated directly
in pseudospin space and subsequently integrated over
the transverse momentum ($k_\perp$) in polar coordinates \cite{graphene Hall}.
Evaluating the retained matrix elements and performing
the momentum integration in
Eq.~\eqref{eq:SM_deltaGamma}, the projected first-order
vertex correction for the bulk-bulk channel takes
the form
\begin{equation}
		\delta\Gamma_y^{\beta\gamma(\rm BB)}(\varepsilon,\varepsilon')
		=
		-\frac{2i\mathcal J}{\pi\ell_B^2}
		\left[
		b^{\beta\gamma}
		\ket{\uparrow}\bra{\downarrow}\otimes a^{m-1}
		-
		a^{\beta\gamma}
		\ket{\downarrow}\bra{\uparrow}
		\otimes(a^\dagger)^{m-1}
		\right]
	\label{eq:SM_deltaGamma_operator}
\end{equation}
	The coefficients $a^{\beta\gamma}$ and $b^{\beta\gamma}$ are given by
\begin{equation}
	a^{\beta\gamma}(\varepsilon,\varepsilon')
	=\int\frac{dq_z}{2\pi}\sum_{n,n'}\,
	\langle \downarrow,\phi_{n'}|
	G^\beta_\eta(\varepsilon,q_z)v_yG^\gamma_\eta(\varepsilon',q_z)
	|\uparrow,\phi_{n-m}\rangle 
	\end{equation}
\begin{equation}
	b^{\beta\gamma}(\varepsilon,\varepsilon')
	=\int\frac{dq_z}{2\pi}\sum_{n,n'}\,
	\langle \uparrow,\phi_{n'-m}|
	G^\beta_\eta(\varepsilon,q_z)v_yG^\gamma_\eta(\varepsilon',q_z)
	|\downarrow,\phi_n\rangle 
	\end{equation}Having determined the disorder-dressed current vertex, we
incorporate it into the current-current correlation kernel
defined in Eq.~(\ref{eq:vertex_corrected_kernel}) to evaluate the
vertex-corrected optical Hall response. As in the
bare-vertex calculation, we decompose the kernel into
bulk-to-bulk (BB) and bulk-to-chiral (BC) contributions, which
are evaluated separately below.

%-----------------------------------------------------------
\subsection{Bulk-Bulk channel}\label{AppenC_Sub1}
%-----------------------------------------------------------
For bulk-bulk (BB) transitions with $n,n' \geq m $, the corresponding
vertex-corrected kernel is obtained by replacing the bare
velocity vertex $v_y$ with the disorder-dressed vertex
$\Gamma_y^{\beta\gamma}$
\begin{equation}
\begin{aligned}
\mathcal{K}_n^{\rm BB(\mathcal{J})}
\propto
\Tr\big[
v_xG^\beta_\eta(\varepsilon,k_z)
\Gamma_y^{\beta\gamma}
G^\gamma_\eta(\varepsilon',k_z)
\big]
\end{aligned}
\label{eq:SM_BB_VC}
\end{equation}
Projecting onto the two pseudospin-Landau orbital
components gives
\begin{equation}
\begin{aligned}
\mathcal{K}_n^{\rm BB(\mathcal{J})}\propto{}&
\big\langle\uparrow,n-m\big|
v_xG^\beta_\eta(\varepsilon,k_z)\Gamma_y^{\beta\gamma}G^\gamma_\eta(\varepsilon',k_z)
\big|\uparrow,n-m\big\rangle+
\big\langle\downarrow,n\big|
v_xG^\beta_\eta(\varepsilon,k_z)\Gamma_y^{\beta\gamma}G^\gamma_\eta(\varepsilon',k_z)
\big|\downarrow,n\big\rangle
\end{aligned}
\label{eq:SM_BB_VC_projection}
\end{equation}
For the $\Delta n=+1$ ($n'= n+1$) channel,
the two orbital-resolved matrix elements are calculated as
\begin{equation}
\begin{aligned}
&\big\langle\uparrow,n-m\big|
v_xG^\beta_\eta(\varepsilon,k_z)\Gamma_y^{\beta\gamma}G^\gamma_\eta(\varepsilon',k_z)
\big|\uparrow,n-m\big\rangle
=0
\end{aligned}
\label{eq:SM_BB_VC_up_plus}
\end{equation}
The down-pseudospin projection becomes
\begin{equation}
\begin{aligned}
\big\langle\downarrow,n\big|
v_xG^\beta_\eta(\varepsilon,k_z)\Gamma_y^{\beta\gamma}G^\gamma_\eta(\varepsilon',k_z)
\big|\downarrow,n\big\rangle
={}&
-4i\mathcal{J}b^{\beta\gamma}(-1)^m\nu_m
\frac{n!}{(n-m+1)!}
\frac{\varepsilon_\beta+v_z\left(k_z+\eta \frac{Q}{2}\right)}{\varepsilon_\beta^2-{\Delta_{\eta,n'}(k_z)}^2} \frac{\varepsilon_\gamma-v_z\left(k_z+\eta \frac{Q}{2}\right)}{\varepsilon_\gamma^2-{\Delta_{\eta,n}(k_z)}^2}
\end{aligned}
\label{eq:SM_BB_VC_down_plus}
\end{equation}
For the $\Delta n=-1$ ($n'=n-1$) channel,
the two orbital-resolved matrix elements are

\begin{equation}
\begin{aligned}
\big\langle\downarrow,n\big|
v_xG^\beta_\eta(\varepsilon,k_z)\Gamma_y^{\beta\gamma}G^\gamma_\eta
\big|\downarrow,n\big\rangle
=0
\end{aligned}
\label{eq:SM_BB_VC_down_minus}
\end{equation}
The up-pseudospin projection becomes
\begin{equation}
\begin{aligned}
\big\langle\uparrow,n-m\big|
v_xG^\beta_\eta(\varepsilon,k_z)\Gamma_y^{\beta\gamma}G^\gamma_\eta(\varepsilon',k_z)
\big|\uparrow,n-m\big\rangle
=&
4i\mathcal{J}a^{\beta\gamma}(-1)^m\nu_m
\frac{(n-1)!}{(n-m)!}
\frac{
	\varepsilon_\beta-v_z\left(k_z+\eta\frac{Q}{2}\right)}{\varepsilon_\beta^2-{\Delta_{\eta,n'}(k_z)}^2}
\frac{\varepsilon_\gamma+v_z\left(k_z+\eta\frac{Q}{2}\right)}{\varepsilon_\gamma^2-{\Delta_{\eta,n}(k_z)}^2}
\end{aligned}
\label{eq:SM_BB_VC_up_minus}
\end{equation}

Since the bulk Landau levels contain both pseudospin
components, the off-diagonal projections of
$\mathcal M_{n'n}^{\beta\gamma}$ in
Eq.~(\ref{eq:SM_M_matrix}) couple the corresponding
Landau orbitals. These projections yield nonvanishing
coefficients $a^{\beta\gamma}$ and $b^{\beta\gamma}$,
generating a finite ladder correction through
Eq.~(\ref{eq:SM_deltaGamma}). Thus, disorder
renormalizes the current vertex in the BB channel.

	%-----------------------------------------------------------
	\subsection{Bulk-Chiral channel}\label{AppenC_Sub2}
	%-----------------------------------------------------------
	
	For bulk-chiral (BC) transitions, the chiral Landau level
	contains only the down-pseudospin component, restricting
	the vertex-corrected kernel to the corresponding orbital
	projection
	
\begin{equation}
	\begin{aligned}
\mathcal{K}_n^{\rm BC(\mathcal{J})}
	\propto
	\big\langle\downarrow,n\big|
	v_xG^\beta_\eta(\varepsilon,k_z)
	\Gamma_y^{\beta\gamma}
	G^\gamma_\eta(\varepsilon',k_z)
	\big|\downarrow,n\big\rangle
	\end{aligned}
	\label{eq:SM_BC_VC}
	\end{equation}

Following the orbital-index constraint established
above, the projected vertex correction for the
BC channel reduces to a single pseudospin-off-diagonal
component,
	\vspace{-2mm}
	
\begin{equation}
\delta\Gamma_y^{\beta\gamma(\mathrm{BC})}
=
-\frac{2i\mathcal J b^{\beta\gamma}_{\rm BC}}{\pi\ell_B^2}
\ket{\uparrow}\bra{\downarrow}
\otimes a^{m-1}
\label{eq:SM_BC_vertex}
	\end{equation}

For the bulk-chiral channel, the Landau-level indices
satisfy $n'\geq m$ and $n<m$. The $\Delta n=+1$
selection rule therefore restricts the transition to
$n=m-1\rightarrow n'=m$. The corresponding
vertex-corrected orbital-projected matrix element is
	\vspace{-3mm}
\begin{equation}
	\begin{aligned}
	\left\langle \downarrow,n\left|
	v_xG^\beta_\eta(\varepsilon,k_z) \Gamma_y^{\beta\gamma(\rm BC)}G^\gamma_\eta(\varepsilon',k_z)
	\right|\downarrow,n\right\rangle=&
	-4i\,(-1)^m \mathcal{J} b^{\beta\gamma}_{\rm BC}\nu_m^2\frac{n!}{(n+1-m)!}
	\frac{
		\varepsilon_\beta-v_z \left(k_z+\eta\frac{Q}{2}\right)
	}{\varepsilon_\beta^2-{\Delta_{\eta,n'}(k_z)}^2}
	\frac{
		\varepsilon_\gamma+v_z\left(k_z+\eta\frac{Q}{2}\right)
	}{\varepsilon_\gamma^2-{{\Delta_{\eta,n}(k_z)}}^2}
	\end{aligned}
	\label{eq:SM_BC_VC_plus}
	\end{equation}

The finite BC vertex correction originates from the
off-diagonal pseudospin coupling between the chiral
state and the complementary component of the bulk
Landau level. This coupling yields a nonvanishing
$b^{\beta\gamma}$ in the projected ladder kernel,
thereby generating a finite vertex correction, as given
in Eq.~(\ref{eq:SM_BC_vertex}) and renormalizing the
bulk-chiral current correlation.
\section{Extension of the Operator Formulation to Tilted
	Multi-Weyl Semimetals}
\label{AppenD}

The extension of the Green's-function formulation to
tilted multi-Weyl semimetals has been established in
Eq.~\eqref{eq:tilted_green_function}, with the
corresponding bulk and chiral denominators given in
Eq.~\eqref{eq:tilted_denominator}. The quadratic
in-plane tilt lifts the degeneracy among the chiral
Landau levels, producing an energy separation of
$2\mathcal T_{\parallel}$ between adjacent levels
and enabling finite-energy chiral-chiral optical
transitions. The effects of tilt on the Landau-level
spectra and the available optical transition channels
are illustrated in Figs.~[\ref{fig:LL_m1_tilted}]
and [\ref{fig:LL_m2_tilted}]. We now explicitly evaluate the
corresponding response kernels within the same
pseudospin-Landau-orbital representation.
\begin{figure}[t]
	\centering
	\includegraphics[width=75.5mm,height=80.5mm]{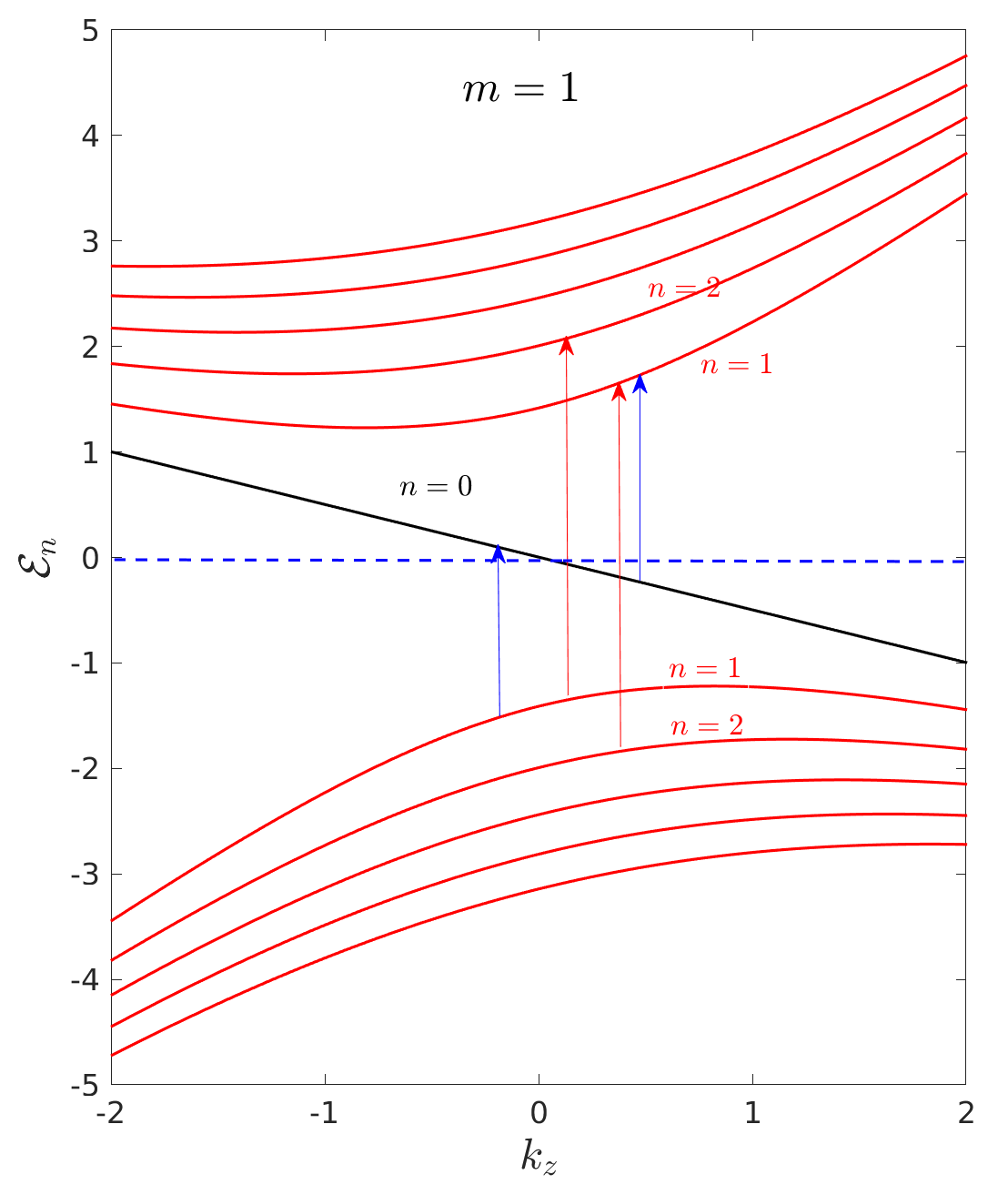}
	\caption{\label{fig:LL_m1_tilted}
		Landau-level spectrum of a tilted single-Weyl semimetal
		($m=1$). The bulk branches ($n\geq1$) are shown in red,
		the chiral $n=0$ mode in black and the chemical potential
		$\mu=0$ by the blue dashed line.
		Tilt modifies the bulk dispersions and the velocity of the
		chiral mode. Red and blue arrows identify bulk-bulk (BB)
		and bulk-chiral (BC) excitations, respectively, connecting
		states at the same $k_z$, with transition energies set by
		their vertical separation.
		The single chiral branch precludes chiral-chiral (CC)
		transitions, irrespective of tilt.	}
\end{figure}
\begin{figure}[b]
	\centering
	\includegraphics[width=75.5mm,height=80.5mm]{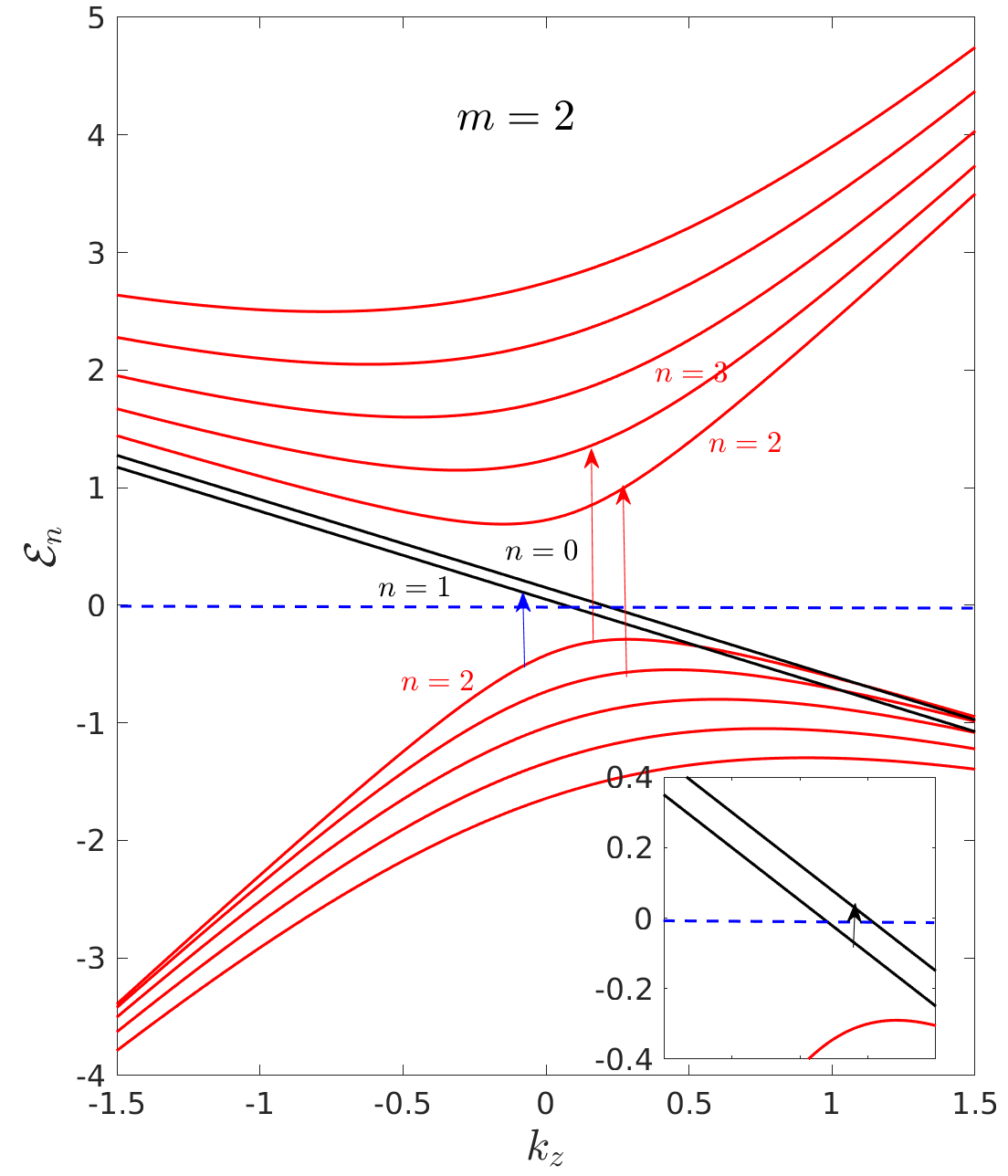}
	\caption{\label{fig:LL_m2_tilted}
		Landau-level dispersion of a tilted double-Weyl
		semimetal ($m=2$).
		Red curves denote the bulk branches ($n\geq2$),
		while black lines represent the two chiral
		Landau levels ($n=0,1$).
		The blue dashed line indicates $\mu=0$.
		Red and blue arrows illustrate bulk-bulk (BB)
		and bulk-chiral (BC) transitions, respectively.
		Unlike the single-Weyl case, the two chiral
		levels acquire distinct energies under the
		quadratic transverse tilt.
		The inset magnifies their splitting near the
		chemical potential, with the black arrow
		indicating a chiral-chiral (CC) transition.
		This splitting enables finite-frequency CC
		excitations, with the adjacent chiral levels
		separated by $2\mathcal{T}_{\parallel}$.
	}
\end{figure}
\subsection{Self-Energy Corrections to the Kubo Kernel}\label{AppenD_Sub1}

To calculate the magneto-optical Hall conductivity
defined in Eq.~\eqref{Optical_conductivity} in the
presence of tilt, we evaluate the bare current-current
correlation kernel in Eq.~\eqref{eq:kernel_m1} using
the Green's function derived for the tilted system in
Eq.~\eqref{eq:tilted_green_function} and the
corresponding transverse velocity vertices in
Eqs.~\eqref{eq:vx_operator_1} and
\eqref{eq:vy_operator_1}.
Unlike the untilted case, these vertices contain
additional pseudospin-diagonal contributions
proportional to
$\nu_{\rm tilt}=\sqrt{2}\,t_\parallel/\ell_B$.

The orbital-resolved decomposition in
Eq.~\eqref{eq:orbital_resoved_LL} remains valid in the presence of tilt.
 Moreover, for $m>1$,
the $n$-dependent contribution
$(2n+1)\mathcal T_\parallel$ to the chiral Landau-level
dispersion lifts the degeneracy among the chiral
levels. Together with the tilt-induced velocity
terms, this enables finite-energy chiral-chiral
optical transitions that are forbidden in the
untilted system, giving rise to a finite contribution
to the magneto-optical Hall response.

Following the orbital projection introduced in
Eq.~\eqref{eq:projected_kernel}, we explicitly evaluate
the corresponding bare correlation kernels for the
bulk-bulk (BB), bulk-chiral (BC), and chiral-chiral
(CC) transition channels in the following subsections.
\subsubsection{\textbf{Bulk-bulk contribution}}\label{AppenD_SubSub1}
For $n\geq m$, both pseudospin-Landau-orbital components are present.
The BB kernel therefore contains the two diagonal orbital projections 
\begin{equation}
\begin{aligned}
K_n^{\rm BB(0)}
&\propto
\langle\downarrow,n|
v_x\mathcal G^\beta_\eta(\varepsilon,k_z) v_y\mathcal{\mathcal{G}_\eta}^\gamma(\varepsilon',k_z)
|\downarrow,n\rangle
+\\&
\langle\uparrow,n-m|
v_x\mathcal G^\beta_\eta(\varepsilon,k_z) v_y\mathcal{G}^\gamma_\eta(\varepsilon',k_z)
|\uparrow,n-m\rangle
\end{aligned}
\end{equation}
The corresponding bulk and chiral Green's-function
denominators are defined as

\begin{equation}
\begin{aligned}
\mathcal N_{n'}^{\beta}(\varepsilon,k_z)
&=
(\varepsilon_\beta-A_{n'}(k_z))^2-\Lambda_{n'}^m(k_z)^2
\\
\mathcal N_{n}^{\gamma}(\varepsilon,k_z)
&=
(\varepsilon_\gamma-A_{n}(k_z))^2-\Lambda_{n}^m(k_z)^2
\end{aligned}
\label{eq:SM_BC_denominators}
\end{equation}

For compactness, we introduce the diagonal
pseudospin-Landau-orbital factors
\begin{equation}
\begin{aligned}
\mathcal U_n^\beta(\varepsilon,k_z)
&=
\varepsilon_\beta
+(\eta v_z+t_z)\left(k_z+\eta\frac{Q}{2}\right)
+\mathcal T_\parallel[2(n-m)+1]
\\
\mathcal V_n^\beta(\varepsilon,k_z)
&=
\varepsilon_\beta
+(-\eta v_z+t_z)\left(k_z+\eta\frac{Q}{2}\right)
+(-1)^m\mathcal T_\parallel(2n+1)
\end{aligned}
\label{eq:SM_orbital_factors}
\end{equation}
For the $\Delta n=+1$ ($n'=n+1$) channel,
the up-spin orbital projection yields
{\small
\begin{equation}
\begin{aligned}
\left\langle \uparrow,n-m\left|
v_x\mathcal G^\beta_\eta(\varepsilon,k_z)
v_y\mathcal{G}^\gamma_\eta(\varepsilon',k_z)
\right|\uparrow,n-m\right\rangle
={}&
\sqrt{n+1}\frac{\nu_{\rm tilt}\sqrt{n+1-m}}
{\mathcal N_{n+1}^\beta\mathcal N_n^\gamma}
\Bigg\{
\mathcal U_{n+1}^\beta
\Bigg[
\nu_{\rm tilt}\sqrt{n-m+1}\,
\mathcal U_n^\gamma
-\nu_m\tilde{\mathcal A}_m
\sqrt{\frac{n!}{(n-m+1)!}}
\Bigg]
\\
&\qquad
+\tilde{\mathcal A}_m
\Bigg[
-\nu_{\rm tilt}\tilde{\mathcal A}_m\sqrt{n+1}
+\nu_m\mathcal U_n^\gamma
\sqrt{\frac{(n-1)!}{(n-m)!}}
\Bigg]
\Bigg\}
\end{aligned}
\label{S106}
\end{equation}
}
The corresponding down-spin orbital projection gives
{\small
\begin{equation}
\begin{aligned}
\left\langle \downarrow,n\left|
v_x\mathcal G^\beta_\eta(\varepsilon,k_z)
v_y\mathcal{G}^\gamma_\eta(\varepsilon',k_z)
\right|\downarrow,n\right\rangle
={}&
4i\,\frac{\nu_{\rm tilt}}
{\mathcal N_{n+1}^\beta\mathcal N_n^\gamma}\sqrt{n+1}
\Bigg\{
-\nu_{\rm tilt}\sqrt{n+1}\,
\mathcal V_{n+1}^\beta\mathcal V_n^\gamma
-\tilde{\mathcal A}_m(-2)^m
\Bigg[
\tilde{\mathcal A}_m(-2)^m\nu_{\rm tilt}
\sqrt{n-m+1}\\&
+\nu_m\mathcal V_n^\gamma
\sqrt{\frac{n!}{(n-m+1)!}}
\Bigg]
\Bigg\}
+\sqrt{n+1}\frac{\nu_m}{\mathcal Q_{n+1}^\beta\mathcal Q_n^\gamma}\sqrt{\frac{n!}{(n+1-m)!}}
\\&\Bigg\{
-(-1)^m\mathcal U_{n+1}^\beta
\Bigg[
\tilde{\mathcal A}_m(-2)^m\nu_{\rm tilt}
\sqrt{n-m+1}
+\nu_m\mathcal V_n^\gamma
\sqrt{\frac{n!}{(n-m+1)!}}
\Bigg]\\&
-\tilde{\mathcal A}_m(-2)^m\nu_{\rm tilt}
\sqrt{n+1}\,\mathcal V_n^\gamma
\Bigg\}
\end{aligned}
\label{eq:SM_BB_down}
\end{equation}
}
Similarly, for the $\Delta n=-1$ ($n'=n-1$)
channel, the up-spin projection becomes
{\small
\begin{equation}
\begin{aligned}
\left\langle \uparrow,n-m\left|
v_x\mathcal G^\beta_\eta(\varepsilon,k_z)
v_y\mathcal{G}^\gamma_\eta(\varepsilon',k_z)
\right|\uparrow,n-m\right\rangle
={}&
4i\,\frac{\nu_{\rm tilt}}{\mathcal N_{n-1}^\beta\mathcal N_n^\gamma}\sqrt{n-m}
\Bigg\{
\mathcal U_{n-1}^\beta
\Big[
\nu_{\rm tilt}\mathcal U_n^\gamma
\sqrt{n-m}
\Big]
+\tilde{\mathcal A}_m
\Bigg[
\nu_{\rm tilt}\tilde{\mathcal A}_m(-2)^m
\sqrt{n-m}
\\&+\nu_m\mathcal U_n^\gamma
\sqrt{\frac{(n-1)!}{(n-m)!}}
\Bigg]
\Bigg\}
+4i\,\frac{\nu_m}{\mathcal Q_{n-1}^\beta\mathcal Q_n^\gamma}\sqrt{\frac{(n-1)!}{(n-m)!}}
\Bigg\{
\mathcal V_{n-1}^\beta
\Bigg[
\nu_{\rm tilt}\tilde{\mathcal A}_m(-2)^m
\sqrt{n-m}
\\
&\qquad\qquad
+(-1)^m\nu_m\mathcal U_n^\gamma
\sqrt{\frac{(n-1)!}{(n-m)!}}
\Bigg]
+\tilde{\mathcal A}_m\nu_{\rm tilt}\mathcal U_n^\gamma
\sqrt{n-m}
\Bigg\}
\end{aligned}
\label{S116}
\end{equation}
}
and the corresponding down-spin projection is
{\small
\begin{equation}
\begin{aligned}
\left\langle \downarrow,n\left|
v_x\mathcal G^\beta_\eta(\varepsilon,k_z)
v_y\mathcal{G}^\gamma_\eta(\varepsilon',k_z)
\right|\downarrow,n\right\rangle
={}&
4i\frac{\nu_m}{\mathcal N_{n-1}^\beta\mathcal N_n^\gamma}\sqrt{n}
\Bigg\{
\mathcal V_{n-1}^\beta
\Bigg[
\nu_{\rm tilt}\sqrt{n}\,
\mathcal V_n^\gamma
+\tilde{\mathcal A}_m(-1)^m\nu_m
\sqrt{\frac{(n-1)!}{(n-m)!}}
\Bigg]
+4^m\mathcal A^2\nu_{\rm tilt}
\sqrt{n-m}
\Bigg\}
\end{aligned}
\label{eq:SM_BB_down_Deltan_minus}
\end{equation}
}
Unlike the untilted system, where the
$\Delta n=\pm1$ transitions exhibit exclusive
orbital selectivity, a finite transverse tilt
($\nu_{\rm tilt}\neq0$) activates the complementary
orbital projections, allowing both
pseudospin-Landau-orbital components to contribute
to either transition direction:
\begin{equation}
\left.
\begin{aligned}
\Delta n=+1:\quad&
\left\{
\begin{aligned}
&
\langle\downarrow,n|
v_x\mathcal G^\beta_\eta(\varepsilon,k_z)
v_y\mathcal{G}^\gamma_\eta(\varepsilon',k_z)
|\downarrow,n\rangle\neq0
\\
&
\langle\uparrow,n-m|
v_x\mathcal G^\beta_\eta(\varepsilon,k_z)
v_y\mathcal{G}^\gamma_\eta(\varepsilon',k_z)
|\uparrow,n-m\rangle\neq0
\end{aligned}
\right.
\\[4pt]
\Delta n=-1:\quad&
\left\{
\begin{aligned}
&
\langle\uparrow,n-m|
v_x\mathcal G^\beta_\eta(\varepsilon,k_z)
v_y\mathcal{G}^\gamma_\eta(\varepsilon',k_z)
|\uparrow,n-m\rangle\neq0
\\
&
\langle\downarrow,n|
v_x\mathcal G^\beta_\eta(\varepsilon,k_z)
v_y\mathcal{G}^\gamma_\eta(\varepsilon',k_z)
|\downarrow,n\rangle\neq0
\end{aligned}
\right.
\end{aligned}
\right\}
\label{eq:SM_tilt_orbital_selectivity}
\end{equation}

The operator formulation thus explicitly resolves
the tilt-induced redistribution of orbital
contributions to the optical Hall response,
while preserving the underlying
$\Delta n=\pm1$ selection rule.

%-----------------------------------------------------------
\subsubsection{\textbf{Bulk-Chiral contribution}}\label{AppenD_SubSub2}
%-----------------------------------------------------------
Bulk-chiral transitions couple the two-component
bulk Landau levels to the single-component chiral
sector. Since the chiral states occupy only the
$|\downarrow,n\rangle$ orbital component, the
corresponding kernel reduces to the projection

\begin{equation}
K_n^{\rm BC(0)}
\propto
\left\langle \downarrow,n\left|
v_x\mathcal G^\beta_\eta(\varepsilon,k_z)
v_y\mathcal{G}^\gamma_\eta(\varepsilon',k_z)
\right|\downarrow,n\right\rangle
\label{eq:SM_BC_trace}
\end{equation}

The corresponding bulk and chiral Green's-function
denominators are defined as

\begin{equation}
\begin{aligned}
\mathcal N_{n+1}^{\beta}(\varepsilon,k_z)
&=
(\varepsilon_\beta-A_{n+1}(k_z))^2-\Lambda_{n+1}^m(k_z)^2
\\
\mathcal N_n^{\gamma}(\varepsilon',k_z)
&=
\varepsilon_\gamma^2
-[E_{\eta,n}^{\rm ch}(k_z)]^2
\end{aligned}
\label{eq:SM_BC_denominators}
\end{equation}

As in the untilted case, the chiral and bulk
Landau-level indices satisfy $n<m$ and $n'\geq m$,
respectively. The $\Delta n=+1$ selection rule
therefore restricts the transition to
$n=m-1\rightarrow n'=m$. In the presence of transverse tilt, the corresponding orbital-projected matrix element becomes
{\small
\begin{equation}
\begin{aligned}
\left\langle \downarrow,n\left|
v_x\mathcal G_\eta(\varepsilon,k_z)
v_y\mathcal{G}^\gamma_\eta(\varepsilon',k_z)
\right|\downarrow,n\right\rangle
{}&=
4i\frac{\nu_{\rm tilt}}{\mathcal N_{n+1}^{\beta}\mathcal N_n^{\gamma}}\sqrt{n+1}
\Bigg\{
-\nu_{\rm tilt}\sqrt{n+1}\,
\mathcal V_n^\gamma\mathcal V_{n+1}^\beta
-\nu_m\tilde{\mathcal A}_m(-2)^m
\mathcal V_n^\gamma
\sqrt{\frac{n!}{(n-m+1)!}}
\Bigg\}
\\
&-4i\frac{\nu_m}{\mathcal N_{n+1}^{\beta}\mathcal N_n^{\gamma}}\mathcal V_n^\gamma
\sqrt{\frac{n!}{(n+1-m)!}}
\Bigg\{
(-1)^m\nu_m\mathcal U_{n+1}^\beta
\sqrt{\frac{n!}{(n-m+1)!}}
+\nu_{\rm tilt}\tilde{\mathcal A}_m(-2)^m
\sqrt{n+1}
\Bigg\}
\end{aligned}
\label{eq:SM_BC_Deltan_plus}
\end{equation}
}

The transverse tilt introduces additional
contributions through the pseudospin-diagonal
velocity vertices, modifying the bulk-chiral
optical coupling while retaining the
single-orbital character of the chiral sector.

%-----------------------------------------------------------
\subsubsection{\textbf{Chiral-chiral contribution}}\label{AppenD_SubSub3}
%-----------------------------------------------------------

For $n,n'<m$, both chiral Landau levels reside
entirely in the $|\downarrow,n\rangle$ orbital
sector. Consequently, the CC kernel involves
only the down-spin orbital projection,

\begin{equation}
K_n^{\rm CC(0)}
\propto
\left\langle\downarrow,n\left|
v_x\mathcal G^\beta_\eta(\varepsilon,k_z)
v_y\mathcal{G}^\gamma_\eta(\varepsilon',k_z)
\right|\downarrow,n\right\rangle
\label{eq:SM_CC_trace}
\end{equation}

Unlike the untilted system, where the chiral
levels are degenerate and the CC optical
response vanishes, transverse tilt lifts
their degeneracy and generates
pseudospin-diagonal velocity matrix elements
between adjacent chiral levels.
To express these contributions compactly,
we introduce the chiral-sector factors

\begin{equation}
\begin{aligned}
\mathcal C_n^\beta(\varepsilon,k_z)
&=
\varepsilon_\beta
+(-\eta v_z+t_z)\left(k_z+\eta\frac{Q}{2}\right)
+\mathcal T_\parallel(2n+1)
\\
\mathcal N_n^{\beta}(\varepsilon,k_z)
&=
\varepsilon_\beta^2
-\left[E_{\eta,n}^{\mathrm{ch}}(k_z)\right]^2
\end{aligned}
\label{eq:SM_CC_factors}
\end{equation}

The corresponding quantities with superscript
$\gamma$ are defined analogously, and their
explicit arguments are suppressed below.

For the $\Delta n=+1$ ($n'=n+1$) channel,
the orbital-projected matrix element becomes
\begin{equation}
\begin{aligned}
\left\langle\downarrow,n\left|
v_x\mathcal G^\beta_\eta(\varepsilon,k_z)
v_y\mathcal{G}^\gamma_\eta(\varepsilon',k_z)
\right|\downarrow,n\right\rangle
={}&
-4i\frac{\nu_{\rm tilt}^2}{\mathcal N_{n+1}^{\beta}\mathcal N_n^{\gamma}}(n+1)
\mathcal C_{n+1}^\beta
\mathcal C_n^\gamma
\end{aligned}
\label{eq:SM_CC_Deltan_plus}
\end{equation}

For the $\Delta n=-1$ ($n'=n-1$) channel,
the corresponding matrix element is

\begin{equation}
\begin{aligned}
\left\langle\downarrow,n\left|
v_x\mathcal G^\beta_\eta(\varepsilon,k_z)
v_y\mathcal{G}^\gamma_\eta(\varepsilon',k_z)
\right|\downarrow,n\right\rangle
={}&
4i\frac{\nu_{\rm tilt}^2}{\mathcal N_{n-1}^{\beta}\mathcal N_n^{\gamma}} n\,
\mathcal C_{n-1}^\beta
\mathcal C_n^\gamma
\end{aligned}
\label{eq:SM_CC_Deltan_minus}
\end{equation}
Both transition amplitudes are proportional
to $\nu_{\rm tilt}^2$ and vanish in the
untilted limit. Thus, for $m>1$,
transverse tilt activates optical transitions
within the chiral Landau-level manifold
without changing the $\Delta n=\pm1$
selection rule. The resulting CC contribution
provides an additional channel for the
magneto-optical Hall response. 

%-----------------------------------------------------------
\subsection{Bethe-Salpeter Vertex Corrections}\label{AppenD_Sub2}
%-----------------------------------------------------------

We now extend the vertex-correction analysis to the
transversely tilted system, following the Bethe-Salpeter
procedure established in Appendix~[\ref{AppenC}].
As in the untilted case, we project the first
impurity-ladder insertion onto the pseudospin-off-diagonal
components with orbital-index changes of magnitude $m-1$.
Within this projection, the transverse tilt modifies
the Landau-level Green's functions and current vertices,
thereby altering the orbital-resolved matrix elements
entering the disorder ladder. Below, we explicitly
evaluate the resulting vertex-corrected kernels for
the bulk-bulk (BB), bulk-chiral (BC), and
chiral-chiral (CC) transition channels.

%-----------------------------------------------------------
\subsubsection{\textbf{Bulk-bulk channel}}\label{AppenD_SubSub1}
%-----------------------------------------------------------

For the tilted BB channel, both pseudospin-Landau-orbital
components contribute to the vertex-corrected kernel.
Transverse tilt modifies the corresponding orbital
projections while preserving the $\Delta n=\pm1$
selection rule. The vertex-corrected kernel is

\begin{equation}
\mathcal{K}_n^{\rm BB(\mathcal{J})}
\propto
\Tr
\left[
v_x \mathcal G^\beta_\eta(\varepsilon,k_z)
\Gamma_y^{\beta\gamma}
 \mathcal G^\gamma_\eta(\varepsilon',k_z)
\right]
\label{eq:SM_BB_VC_tilt}
\end{equation}

For $\Delta n=+1$, the two orbital-projected
matrix elements are
\begin{equation}
\begin{aligned}
\left\langle \uparrow,n-m\left|
v_x\mathcal G^{\beta}(\varepsilon,k_z)
\Gamma_y^{\beta\gamma}(\varepsilon',k_z)
\mathcal G^{\gamma}
\right|\uparrow,n-m\right\rangle
&=
4i\mathcal{J}b^{\beta\gamma}\,\frac{\nu_{\rm tilt}}{\mathcal N_{n+1}^\beta\mathcal N_n^\gamma}
2^m\,\tilde{\mathcal{A}}\sqrt{\frac{n!}{(n-m+1)!}}
\sqrt{n+1-m}\,
\mathcal U_{n+1}^{\beta}
\end{aligned}
\label{eq:SM_BB_VC_up_plus}
\end{equation}
\begin{equation}
\begin{aligned}
\left\langle \downarrow,n\left|
v_x\mathcal G^{\beta}(\varepsilon,k_z)
\Gamma_y^{\beta\gamma}
\mathcal G^{\gamma}(\varepsilon',k_z)
\right|\downarrow,n\right\rangle
={}&
-\frac{4i\mathcal J b^{\beta\gamma}}
{\mathcal N_{n+1}^\beta\mathcal N_n^\gamma}
\Bigg[
\nu_{\rm tilt}\tilde{\mathcal A}(-2)^m
\sqrt{\frac{n!}{(n-m+1)!}}
\sqrt{n+1}\,
\mathcal V_n^\gamma
\\
&\qquad
+\nu_m(-1)^m
\frac{n!}{(n-m+1)!}
\mathcal U_{n+1}^\beta
\mathcal V_n^\gamma
\Bigg]
\end{aligned}
\label{eq:SM_BC_VC_tilt}
\end{equation}
For $\Delta n=-1$, the corresponding
matrix elements are
{\small
\begin{equation}
\begin{aligned}
\left\langle \uparrow,n-m\left|
v_x\mathcal G^\beta_\eta(\varepsilon,k_z)
\Gamma_y^{\beta\gamma}
\mathcal G^\gamma_\eta(\varepsilon',k_z)
\right|\uparrow,n-m\right\rangle
={}&
4i\frac{\mathcal{J}a^{\beta\gamma}}{\mathcal N_{n-1}^\beta\mathcal N_n^\gamma}\,\left[\nu_{\rm tilt}\tilde{\mathcal A}\,2^m
\sqrt{\frac{(n-1)!}{(n-m)!}}
\sqrt{n-m}\,
\mathcal U_n^\gamma
+\nu_m(-1)^m
\frac{(n-1)!}{(n-m)!}
\mathcal V_{n-1}^\beta
\mathcal U_n^\gamma\right]
\end{aligned}
\label{eq:SM_BB_VC_up_minus}
\end{equation}
}
\begin{equation}
 \begin{aligned}
 &\left\langle \downarrow,n\left|
 v_x\mathcal G^{\beta}(\varepsilon,k_z)
 \Gamma_y^{\beta\gamma}
 \mathcal G^{\gamma}(\varepsilon',k_z)
 \right|\downarrow,n\right\rangle
 =
 4i\mathcal{J}a^{\beta\gamma}\,\frac{\nu_{\rm tilt}}{\mathcal N_{n-1}^\beta\mathcal N_n^\gamma}\tilde{\mathcal A}(-2)^m
 \sqrt{\frac{(n-1)!}{(n-m)!}}
 \sqrt{n-1}\,
 \mathcal V_{n-1}^{\beta}
 \end{aligned}
 \label{eq:SM_BB_VC_down_minus}
 \end{equation}

%-----------------------------------------------------------
\subsubsection{\textbf{Bulk-chiral channel}}\label{AppenD_SubSub2}
%-----------------------------------------------------------

For the tilted BC channel, the chiral Landau level
remains confined to the down-pseudospin sector,
while transverse tilt modifies its coupling to
the bulk states. The vertex-corrected kernel
therefore retains the single-orbital projection

\begin{equation}
\mathcal K_n^{BC(\mathcal{J})}
\propto
\big\langle\downarrow,n\big|
v_x\mathcal G^\beta_\eta(\varepsilon,k_z)
\Gamma_y^{\beta\gamma}
\mathcal G^\gamma_\eta(\varepsilon',k_z)
\big|\downarrow,n\big\rangle
\label{eq:SM_BC_VC_tilt}
\end{equation}

As in the untilted case, the allowed bulk-chiral
transition is fixed by the Landau-level selection
rule. Transverse tilt modifies the corresponding
orbital-projected matrix element without changing
this selection rule. The resulting contribution is

\begin{equation}
\begin{aligned}
\left\langle\downarrow,n\left|
v_x\mathcal G^\beta_\eta(\varepsilon,k_z)
\Gamma_y^{\beta\gamma}
\mathcal G^\gamma_\eta(\varepsilon',k_z)
\right|\downarrow,n\right\rangle
=&
-\frac{4i\mathcal{J}b_{\rm BC}^{\beta\gamma}}{\pi\ell_B^2}
\sqrt{\frac{n!}{(n-m+1)!}}\,
\frac{\mathcal C_{n}^{\gamma}}{\mathcal N_{n+1}^{\beta}\mathcal N_n^{\gamma}}\sqrt{n+1}\\&
\Bigg[
\nu_{\rm tilt}\tilde{\mathcal A}(-2)^m
\sqrt{n+1}
+(-1)^m\nu_m
\sqrt{\frac{n!}{(n+1-m)!}}\,
\mathcal U_{n+1}^{\beta}
\Bigg]
\end{aligned}
\label{eq:SM_BC_VC_tilt}
\end{equation}

The finite vertex correction reflects the coupling
between the chiral orbital sector and the
complementary pseudospin component of the bulk
Landau level, with transverse tilt modifying
the associated current matrix elements.

%-----------------------------------------------------------
\subsubsection{\textbf{Chiral-chiral channel}}
\label{AppenD_SubSub3}
%-----------------------------------------------------------

Unlike the bulk Landau levels ($n\geq m$), which
comprise two pseudospin-Landau-orbital components,
$\ket{\uparrow,\phi_{n-m}}$ and
$\ket{\downarrow,\phi_n}$, the chiral Landau levels
($n<m$) reside exclusively in the
$\ket{\downarrow,\phi_n}$ sector in both the
untilted and tilted systems.
As established in Appendix~\ref{AppenC}, the
retained components of the impurity-ladder insertion
mediate the transitions
\begin{equation}
\begin{aligned}
\ket{\downarrow,\phi_n}
&\xrightarrow{\sigma_+\otimes a^{m-1}}
\ket{\uparrow,\phi_{n-m+1}},\\
\ket{\uparrow,\phi_{n-m}}
&\xrightarrow{\sigma_-\otimes(a^\dagger)^{m-1}}
\ket{\downarrow,\phi_{n-1}}.
\end{aligned}
\end{equation}
Physically, these processes reflect the intrinsic
coupling between pseudospin and Landau-orbital
degrees of freedom, whereby a pseudospin flip is
accompanied by an orbital-index change of magnitude
$m-1$, governed by the topological charge $m$.
While the two-component structure of the bulk
states accommodates such coupled pseudospin-orbital
transitions, the fully down-pseudospin-polarized
chiral subspace lacks the complementary
$\ket{\uparrow,\phi_{n-m}}$ component required
for these processes. Since the transverse tilt
preserves this pseudospin polarization, the
projected first-order vertex correction to the
CC current kernel vanishes in both the untilted
and tilted systems,
\begin{equation}
\begin{aligned}
\delta\mathcal{K}_n^{\rm CC(\mathcal{J})}
\propto{}&
\big\langle\downarrow,\phi_n\big|
v_x\mathcal G^\beta_\eta
\delta\Gamma_y^{\rm CC}
\mathcal G^\gamma_\eta
\big|\downarrow,\phi_n\big\rangle
=0.
\end{aligned}
\label{eq:SM_CC_vertex_zero}
\end{equation}

In the untilted limit, the degeneracy of the
chiral Landau levels precludes finite-energy
CC optical transitions. For $m>1$, the transverse
tilt lifts this degeneracy, enabling transitions
between $\ket{\downarrow,\phi_n}$ and
$\ket{\downarrow,\phi_{n\pm1}}$, with both orbital
indices restricted to the chiral sector, and
producing a resonance near
$\hbar\omega\simeq2\mathcal T_\parallel$.
These transitions are mediated by the
pseudospin-diagonal components of the bare velocity
vertices, which change the Landau-orbital index
while preserving pseudospin. In contrast, the projected disorder vertex in
Eq.~\eqref{eq:SM_deltaGamma_operator} requires
a pseudospin flip, which is forbidden within the
fully polarized chiral subspace. Consequently,
although impurity scattering broadens the chiral
Landau-level spectral functions through the
self-energy correction, it does not renormalize
their coupling to the electromagnetic field
through the retained first-order vertex correction.
Physically, despite the disorder-induced spectral
broadening, the incident photons couple to the
chiral Landau-level electrons through their bare
velocity vertices, as if the light-matter coupling
were unaffected by impurity scattering.

Consequently, the interplay between the
monopole-charge-dependent pseudospin-orbital coupling
and the restricted pseudospin structure of the
chiral Landau levels gives rise to channel-selective
vertex renormalization within the adopted
orbital-resolved formulation: bulk-bulk (BB) and
bulk-chiral (BC) transitions acquire finite vertex
corrections, whereas the chiral-chiral (CC) channel
remains unaffected by the projected first-order
vertex correction, irrespective of tilt.

%===========================================================
\section{Consistency Check: Equivalence of the Operator and
	Laguerre-Polynomial Self-Energy Kernels in the Single-Weyl Limit}\label{AppenE}
%===========================================================

We verify the generalized operator formulation by
recovering the conventional Laguerre-polynomial
self-energy kernel in the untilted single-Weyl limit,
$m=1$ and $t_z=t_\parallel=0$.
In this limit, the Landau-orbital operators reduce to
$a^{m-1}=(a^\dagger)^{m-1}=1$.
Substituting these conditions into the transverse
velocity operators defined in
Eqs.~\eqref{eq:vx_operator} and \eqref{eq:vy_operator},
we obtain the normalized velocity vertices $
v_x=\sigma_x, v_y=\sigma_y$
where
\begin{equation}
\sigma_x=
\begin{pmatrix}
0&1\\
1&0
\end{pmatrix},
\qquad
\sigma_y=
\begin{pmatrix}
0&-i\\
i&0
\end{pmatrix}
\end{equation}
Thus, the current kernel reduces to an ordinary
pseudospin matrix trace. For this consistency check, we focus on the
bulk-bulk (BB) contribution, involving Landau
levels $n,n'\geq1$. We employ the
Laguerre-polynomial Green's function for bulk state ($n'\geq 1$) established
in Eqs.~\eqref{eq:SM_GF_check_general} and
\eqref{eq:SM_GF_check_m1_bulk}, incorporating
the disorder self-energy through
$\varepsilon_\beta=\varepsilon+
i\hbar\beta/(2\tau_q)$.
Using the pseudospin projectors
$\mathcal P_\pm=(\sigma_0\pm\sigma_z)/2$,
the corresponding Green's function takes
the explicit matrix form
	\begin{equation}
	\begin{aligned}
	G^\beta_{\eta}(\varepsilon,\mathbf{k})
	={}&
	i e^{-x/2}
	\sum_{n'\geq 1}
	\frac{(-1)^{n'}}
	{\varepsilon_\beta^2-\Delta_{\eta,n'}^2(k_z)}
	\begin{pmatrix}
	-2\mathcal L_{n'-1}(x)
	(\varepsilon_\beta+\hbar v_z k_z)
	&
	-4\hbar \mathcal{A} k_\perp e^{-i\theta}
	\mathcal L_{n'-1}^{1}(x)
	\\[2mm]
	-4\hbar \mathcal{A} k_\perp e^{i\theta}
	\mathcal L_{n'-1}^{1}(x)
	&
	2\mathcal L_{n'}(x)
	(\varepsilon_\beta-\hbar v_z k_z)
	\end{pmatrix},
	\qquad
	x=2\ell_B^2k_\perp^2.
	\end{aligned}
	\label{eq:SM_Laguerre_G_matrix}
	\end{equation}
Here, $\mathcal L_{n'}(x)\equiv \mathcal L_{n'}^0(x)$.
The second Green's function
$G_{\eta}^\gamma(\varepsilon',\mathbf{k})$
follows by replacing
$(n',\varepsilon,\beta)$ with
$(n,\varepsilon',\gamma)$.
Substituting Eq.~\eqref{eq:SM_Laguerre_G_matrix}
into the optical Hall kernel defined in
Eq.~\eqref{eq:kernel_m1}, the BB contribution
is evaluated from the matrix product
$\sigma_x G^\beta_\eta \sigma_y G^\gamma_\eta$.
For compactness, we define the bulk Green's-function
denominators as

\begin{equation}
\begin{aligned}
\mathcal N_{n'}^\beta(\varepsilon,k_z)
&=
\varepsilon_\beta^2
-\left[\Delta_{\eta,n'}^{\mathcal B}(k_z)\right]^2
\\
\mathcal N_n^\gamma(\varepsilon',k_z)
&=
\varepsilon_\gamma^2
-\left[\Delta_{\eta,n}^{\mathcal B}(k_z)\right]^2
\end{aligned}
\label{eq:SM_BB_denominators}
\end{equation}
Explicit matrix multiplication yields

\begin{equation}
\begin{aligned}
\sigma_xG_{\eta}^\beta
\sigma_yG_{\eta}^\gamma
={}&
-\frac{(-1)^{n+n'}e^{-x}}
{\mathcal N_{n'}^\beta
	\mathcal N_n^\gamma}
\begin{pmatrix}
\mathcal R_{11}^{\beta\gamma}
&
\mathcal R_{12}^{\beta\gamma}
\\
\mathcal R_{21}^{\beta\gamma}
&
\mathcal R_{22}^{\beta\gamma}
\end{pmatrix}
\end{aligned}
\label{eq:SM_BB_matrix_product}
\end{equation}
where the matrix elements are given by
	\begin{equation}
	\left.
	\begin{aligned}
	\mathcal R_{11}^{\beta\gamma}
	=-16i e^{2i\theta}k_\perp^2
	\mathcal A^2\hbar^2
	\mathcal L_{n-1}^{1}(x)\mathcal L_{n'-1}^{1}(x)
	-4i\mathcal L_{n-1}(x)\mathcal L_n'(x)
	(\varepsilon_\beta-\hbar v_zk_z)
	(\varepsilon_\gamma+\hbar v_zk_z)
	\\[2mm]
	\mathcal R_{12}^{\beta\gamma}
	=	-8i e^{-i\theta}k_\perp
	\mathcal A\hbar
	\mathcal L_{n-1}^{1}(x)\mathcal L_n'(x)
	(\varepsilon_\beta-\hbar v_zk_z)
	+8i e^{i\theta}k_\perp
	\mathcal A\hbar
	\mathcal L_{n}(x)\mathcal L_{n'-1}^{1}(x)
	(\varepsilon_\gamma-\hbar v_zk_z)
	\\[2mm]
	\mathcal R_{21}^{\beta\gamma}
	=-8i e^{i\theta}k_\perp
	\mathcal A\hbar
	\mathcal L_{n-1}^{1}(x)\mathcal L_{n-1}(x)
	(\varepsilon_\beta+\hbar v_zk_z)
	+8i e^{-i\theta}k_\perp
	\mathcal A\hbar
	\mathcal L_{n-1}(x)\mathcal L_{n'-1}^{1}(x)
	(\varepsilon_\gamma+\hbar v_zk_z)
	\\[2mm]
	\mathcal R_{22}^{\beta\gamma}
	=16i e^{-2i\theta}k_\perp^2
	\mathcal A^2\hbar^2
	\mathcal L_{n-1}^{1}(x)\mathcal L_{n'-1}^{1}(x)
	+4i\mathcal L_{n}(x)\mathcal L_{n'-1}(x)
	(\varepsilon_\gamma-\hbar v_zk_z)
	(\varepsilon_\beta+\hbar v_zk_z)
	\end{aligned}
	\right\}
	\label{eq:SM_BB_matrix_elements}
	\end{equation}
Taking the pseudospin trace of
Eq.~\eqref{eq:SM_BB_matrix_product}
eliminates the off-diagonal matrix elements,
yielding
\begin{equation}
	\begin{aligned}
	\operatorname{Tr}
	\left[
	\sigma_x\mathcal G_{{\eta}}^\beta
	\sigma_y\mathcal G_{\eta}^\gamma
	\right]
	={}&
	4i\mathcal L_{n}(x)\mathcal L_{n'-1}(x)
	(\varepsilon_\gamma-\hbar v_zk_z)
	(\varepsilon_\beta+\hbar v_zk_z)
	-4i\mathcal L_{n-1}(x)\mathcal L_{n'}(x)
	(\varepsilon_\beta-\hbar v_zk_z)
	(\varepsilon_\gamma+\hbar v_zk_z)
	\\
	&+32k_\perp^2\mathcal A^2\hbar^2
	\mathcal L_{n'-1}^{1}(x)\mathcal L_{n-1}^{1}(x)
	\sin(2\theta)
	\end{aligned}
	\label{eq:SM_BB_trace}
	\end{equation}

We now substitute the angular-integrated trace
into the bare-bubble contribution to the
optical Hall kernel, defined as
\begin{equation}
\begin{aligned}
\sum_{n,n'\geq 1}
 K_{nn'}^{\mathrm{BB}(0)}
(\varepsilon,\varepsilon')
={}&
\sum_{\beta,\gamma=\pm1}
\frac{\beta\gamma}{(2\pi i)^2}
\int\frac{d^3k}{(2\pi)^3}
\operatorname{Tr}\left[
\sigma_xG_{{\eta}}^{\beta}(\varepsilon,\mathbf k)
\sigma_yG_{\eta}^{\gamma}(\varepsilon',\mathbf k)
\right]
\end{aligned}
\label{eq:SM_BB_bubble_kernel}
\end{equation}
Here, the superscript $(0)$ denotes the bare
current vertices, while the Green's functions
include the disorder self-energy.
Using cylindrical coordinates,
$d^3k=k_\perp\,dk_\perp\,d\theta\,dk_z$,
and resolving the two Green's functions
into their Landau-level contributions,
we obtain
	\begin{equation}
	\begin{aligned}
	\sum_{n,n'\geq1}
	K_{nn'}^{\mathrm{BB}(0)}
	(\varepsilon,\varepsilon')
	={}&
	\sum_{\beta,\gamma=\pm1}
	\frac{\beta\gamma}{(2\pi i)^2}
	\sum_{n,n'\geq1}
	\int
	\frac{k_\perp\,dk_\perp\,d\theta\,dk_z}
	{(2\pi)^3}
\operatorname{Tr}\left[
\sigma_xG_{{\eta}}^{\beta}(\varepsilon,\mathbf k)
\sigma_yG_{\eta}^{\gamma}(\varepsilon',\mathbf k)
\right]
	\end{aligned}
	\label{eq:SM_BB_kernel_cylindrical}
	\end{equation}
Substituting Eq.~\eqref{eq:SM_BB_trace}
and performing the angular integration,
the BB kernel reduces to
	\begin{equation}
	\begin{aligned}
	\sum_{n,n'\geq1}
 K_{nn'}^{\mathrm{BB}(0)}
	(\varepsilon,\varepsilon')
	={}&
	-\sum_{\beta,\gamma=\pm1}
	\frac{\beta\gamma}{(2\pi i)^2}
	\sum_{n,n'\geq1}
	\int
	\frac{k_\perp\,dk_\perp\,dk_z}{(2\pi)^3}
	\frac{(-1)^{n+n'}e^{-x}}
	{\mathcal N_{n'}^\beta(\varepsilon,k_z)
		\mathcal N_n^\gamma(\varepsilon',k_z)}
	\\
	&\times 8\pi i
	\Big[
	\mathcal L_{n}(x)\mathcal L_{n'-1}(x)
	(\varepsilon_\gamma-\hbar v_zk_z)
	(\varepsilon_\beta+\hbar v_zk_z)
	-\mathcal L_{n-1}(x)\mathcal L_{n'}(x)
	(\varepsilon_\beta-\hbar v_zk_z)
	(\varepsilon_\gamma+\hbar v_zk_z)
	\Big]
	\end{aligned}
	\label{eq:SM_BB_kernel_after_theta}
	\end{equation}
To evaluate the remaining transverse-momentum
integral, we have already introduced the dimensionless
variable $x=2k_\perp^2\ell_B^2$, for which
$dx=4\ell_B^2k_\perp\,dk_\perp$.
The radial integration can then be performed
using the orthogonality relation

\begin{equation}
\int_0^\infty dx\,x^\alpha e^{-x}
\mathcal L_n^\alpha(x)\mathcal L_{n'}^\alpha(x)
=
\frac{\Gamma(n+\alpha+1)}{n!}
\delta_{n,n'}
\label{eq:SM_Laguerre_orthogonality}
\end{equation}
For the ordinary Laguerre polynomials
($\alpha=0$), this gives
\begin{equation}
\begin{aligned}
&\int_0^\infty k_\perp\,dk_\perp\,
e^{-x}\mathcal L_{n'}(x)\mathcal L_{n-1}(x)
=
\frac{1}{4\ell_B^2}\delta_{n',n-1}
\\
&\int_0^\infty k_\perp\,dk_\perp\,
e^{-x}\mathcal L_{n'-1}(x)\mathcal L_n(x)
=
\frac{1}{4\ell_B^2}\delta_{n',n+1}
\end{aligned}
\label{eq:SM_BB_radial_integrals}
\end{equation}
Thus, the transverse-momentum integration
enforces the adjacent-Landau-level selection
rule $\Delta n=n'-n=\pm1$. For both allowed transitions,
$(-1)^{n+n'}=-1$. Substituting these results
into Eq.~\eqref{eq:SM_BB_kernel_after_theta}
and relabeling the Landau-level indices,
we obtain
\begin{equation}
\begin{aligned}
&\sum_{n,n'\geq1}
K_{nn'}^{\mathrm{BB}(0)}
(\varepsilon,\varepsilon')
\\
&=
-\frac{i}{\ell_B^2}
\sum_{\beta,\gamma=\pm1}
\beta\gamma
\int\frac{dk_z}{(2\pi)^4}
\sum_{n=1}^{\infty}
\left(
\Pi_{n',n+1}
-
\Pi_{n',n-1}
\right)
\\
&=
-\frac{i}{\ell_B^2}
\sum_{\beta,\gamma=\pm1}
\beta\gamma
\int\frac{dk_z}{(2\pi)^4}
\sum_{n=1}^{\infty}
\left(
\Pi_{\Delta n=+1}
-
\Pi_{\Delta n=-1}
\right)
\end{aligned}
\label{eq:SM_BB_reduced_kernel}
\end{equation}
where the two contributions are defined by
\begin{equation}
\left.
\begin{aligned}
\Pi_{\Delta n=+1}
(\varepsilon,\varepsilon',k_z)
&=
\frac{
	(\varepsilon_\beta-\hbar v_zk_z)
	(\varepsilon_\gamma+\hbar v_zk_z)
}{
	\mathcal N_{n+1}^\beta(\varepsilon,k_z)
	\mathcal N_{n}^\gamma(\varepsilon',k_z)
}
\\[2mm]
\Pi_{\Delta n=-1}
(\varepsilon,\varepsilon',k_z)
&=
\frac{
	(\varepsilon_\gamma-\hbar v_zk_z)
	(\varepsilon_\beta+\hbar v_zk_z)
}{
	\mathcal N_{n-1}^\beta(\varepsilon,k_z)
	\mathcal N_n^\gamma(\varepsilon',k_z)
}
\end{aligned}
\right\}
\label{eq:SM_BB_Pi_definitions}
\end{equation}

The two terms in
Eq.~\eqref{eq:SM_BB_Pi_definitions}
correspond to the adjacent-Landau-level
transitions $\Delta n=\pm1$.
To establish their correspondence with
our generalized operator formulation,
we specialize the orbital-resolved BB
matrix elements,
Eqs.~\eqref{S63} and
\eqref{eq:SM_BB_up_Deltan_minus},
to the untilted single-Weyl limit
$m=1$.
In this limit, the Landau-level
prefactors reduce to

\begin{equation}
\left.
\frac{n!}{(n+1-m)!}
\right|_{m=1}=1,
\qquad
\left.
\frac{(n-1)!}{(n-m)!}
\right|_{m=1}=1
\label{eq:SM_BB_m1_weights}
\end{equation}

Identifying the corresponding
single-Weyl Green's-function denominators,
the two orbital-resolved contributions
recover the same adjacent-level
propagator products obtained from the
Laguerre-polynomial calculation:

\begin{equation}
\left.
\begin{aligned}
\Delta n=+1:\quad&
K_{n,\phi_n}^{\rm BB(0)}
\propto
\Pi_{\Delta_n=+1}
\\
&
K_{n,\phi_{n-1}}^{\rm BB(0)}=0
\\[2mm]
\Delta n=-1:\quad&
K_{n,\phi_{n-1}}^{\rm BB(0)}
\propto
\Pi_{\Delta_n=-1}
\\
&
K_{n,\phi_n}^{\rm BB(0)}=0
\end{aligned}
\right\}
\label{eq:SM_BB_operator_Laguerre_correspondence}
\end{equation}
Here, the proportionality factors contain
the corresponding velocity matrix elements
and common normalization factors.
Thus, in the untilted single-Weyl limit,
our generalized operator formulation
recovers the adjacent-Landau-level
propagator products $\Pi_{\Delta n=\pm1}$
obtained independently from the conventional
Laguerre-polynomial approach in
Eq.~\eqref{eq:SM_BB_Pi_definitions}.
Beyond this agreement, the operator
formulation explicitly resolves the orbital
origin of each contribution, which is not
directly apparent in the conventional
Laguerre-polynomial representation.
Specifically, the $\Delta n=+1$ channel
is supported exclusively by
$\ket{\downarrow,n}$, whereas the
$\Delta n=-1$ channel is supported by
$\ket{\uparrow,n-1}$, with the complementary
orbital remaining inactive in each case.
This recovery provides a nontrivial
consistency check of our generalized
operator framework while revealing its
additional microscopic resolution.
By preserving the pseudospin-Landau-orbital
structure, the formulation systematically accommodates
multi-Weyl semimetals with higher-order transverse
momentum couplings $k_\perp^m$ ($m\geq1$),
providing a unified framework for evaluating
disorder-induced self-energy and Bethe-Salpeter
vertex corrections.
More broadly, the operator-based approach offers
a systematic route to disorder-averaged response
calculations in other Landau-quantized systems,
while retaining the full orbital structure of
the current vertices.
%===========================================================
\section{Parameters Used in Calculations}\label{AppenF}
%===========================================================
The model parameters used in the numerical evaluation of the
magneto-optical Hall conductivity are summarized in Table~\ref{tab:parameters}.
For all winding numbers, the magnetic field and chemical potential
are fixed at $B=1\,\mathrm{T}$ and $\mu=0$, respectively, while the
longitudinal tilt parameter satisfies $t_z=v_z/2$.
The Landau-level summations are truncated to five bulk
levels, $n=m,\ldots,m+4$, for each winding number $m$.
The quasiparticle scattering time $\tau_q$ is taken
to be of order $10^{-14}\,\mathrm{s}$, while the
disorder strength is fixed at
$\mathcal{J}=0.05\,{(\hbar v_F)}^2\ell_B$, with $\mathcal{J}$
expressed in units of $(\mathrm{energy})^2 \times \mathrm{volume}$.
Within the Born approximation, the quantum scattering
time is determined by the imaginary part of the
retarded disorder self-energy evaluated at the
Fermi energy,
\begin{equation}
\frac{1}{\tau_q}
=
-\frac{2}{\hbar}
\operatorname{Im}\Sigma^R(\hbar\omega)|_{\omega=0}
\label{eq:SM_tau_q}
\end{equation}
where $\Sigma^R(\hbar\omega)$ denotes the
retarded disorder self-energy\cite{Greens_SingleWeyl}.
The resulting quasiparticle broadening enters the
retarded and advanced Green's functions through
the imaginary energy shifts
$i\hbar\beta/(2\tau_q)$.
	\begin{table}[H]
		\caption{Model parameters used in the numerical calculations
			with winding numbers $m=1,2,3$.}
		\label{tab:parameters}
		\centering
		\begin{ruledtabular}
			\begin{tabular}{ccccc}
				$m$ &
				$\hbar v_z$ (eV\,\char"C5{}) &
				$\hbar t_z$ (eV\,\char"C5{}) &
				$\hbar t_{\parallel}$ (eV\,\char"C5{}$^2$) &
				$\mathcal{A}$ (eV\,\char"C5{}$^m$) \\
				\hline
				1 & 1.0 & 0.5  & 0.005 & 0.40 \\
				2 & 1.5 & 0.75 & 0.050 & 0.20 \\
				3 & 2.0 & 1.0  & 0.020 & 0.09
			\end{tabular}
		\end{ruledtabular}
	\end{table}

\end{widetext}

\end{document}